%% file: main.tex
\documentclass[sigconf,nonacm]{acmart}
\AtBeginDocument{%
  }

\usepackage{subcaption}
\usepackage{float}
\usepackage{placeins}
\usepackage{needspace}
\usepackage{stfloats}

\usepackage{CJKutf8}
\makeatletter
\let\revisionCJKaddcmap\CJK@addcmap
\def\CJK@addcmap#1{%
  \pdfnobuiltintounicode\font@name
  \revisionCJKaddcmap{#1}}
\makeatother

\begin{document}

\title[It Is Not the Phrase; It Is the Expectation]{It Is Not the Phrase; It Is the Expectation: Understanding User Perceptions of Contrastive Negation in AI-Generated Responses}

\author{Guobin Wang}
\authornotemark[2]
\affiliation{%
  \institution{Tsinghua University}
  \department{Department of Automation}
  \city{Beijing}
  \country{China}}
\email{wang-gb23@mails.tsinghua.edu.cn}
\thanks{\textsuperscript{$\dagger$}These authors contributed equally}

\author{Xiaoce Wang}
\authornotemark[2]
\affiliation{%
  \institution{Tsinghua University}
  \department{Department of Computer Science}
  \city{Beijing}
  \country{China}}
\email{wangxc23@mails.tsinghua.edu.cn}

\author{Minqian Yang}
\affiliation{%
  \institution{Tsinghua University}
  \department{Department of Industrial Engineering}
  \city{Beijing}
  \country{China}}
\email{yangmq22@mails.tsinghua.edu.cn}

\author{Pei-Luen Patrick Rau}
\affiliation{%
  \institution{Tsinghua University}
  \department{Department of Industrial Engineering}
  \city{Beijing}
  \country{China}}
\email{rpl@tsinghua.edu.cn}

\renewcommand{\shortauthors}{Wang et al.}

\begin{abstract}
Recognizable AI writing habits attract public criticism, but their
implications for designing conversational interfaces remain unclear.
We examine Contrastive
Negation (``not X, but Y'') as a case.
Two online experiments ($N = 242$), informed by formative interviews
and material validation, distinguished response form, negated content,
and interlocutor expectations. The construction showed no consistent
evaluative or behavioral penalty and slightly increased anthropomorphism.
Unexpectable negations increased autonomy threat only under human
expectation; compatibility reduced it under AI disclosure.
The same supportive replies were received differently across frames:
their mood advantage under AI disclosure disappeared under human
expectation. Within the human-expected frame, inferred AI authorship
accompanied poorer evaluations. Together, the findings distinguish AI
recognizability from response quality and acceptance, and motivate
grounding attributed user positions and aligning language with
interface-created expectations.

\end{abstract}



\begin{teaserfigure}
  \centering
  \includegraphics[width=\linewidth]{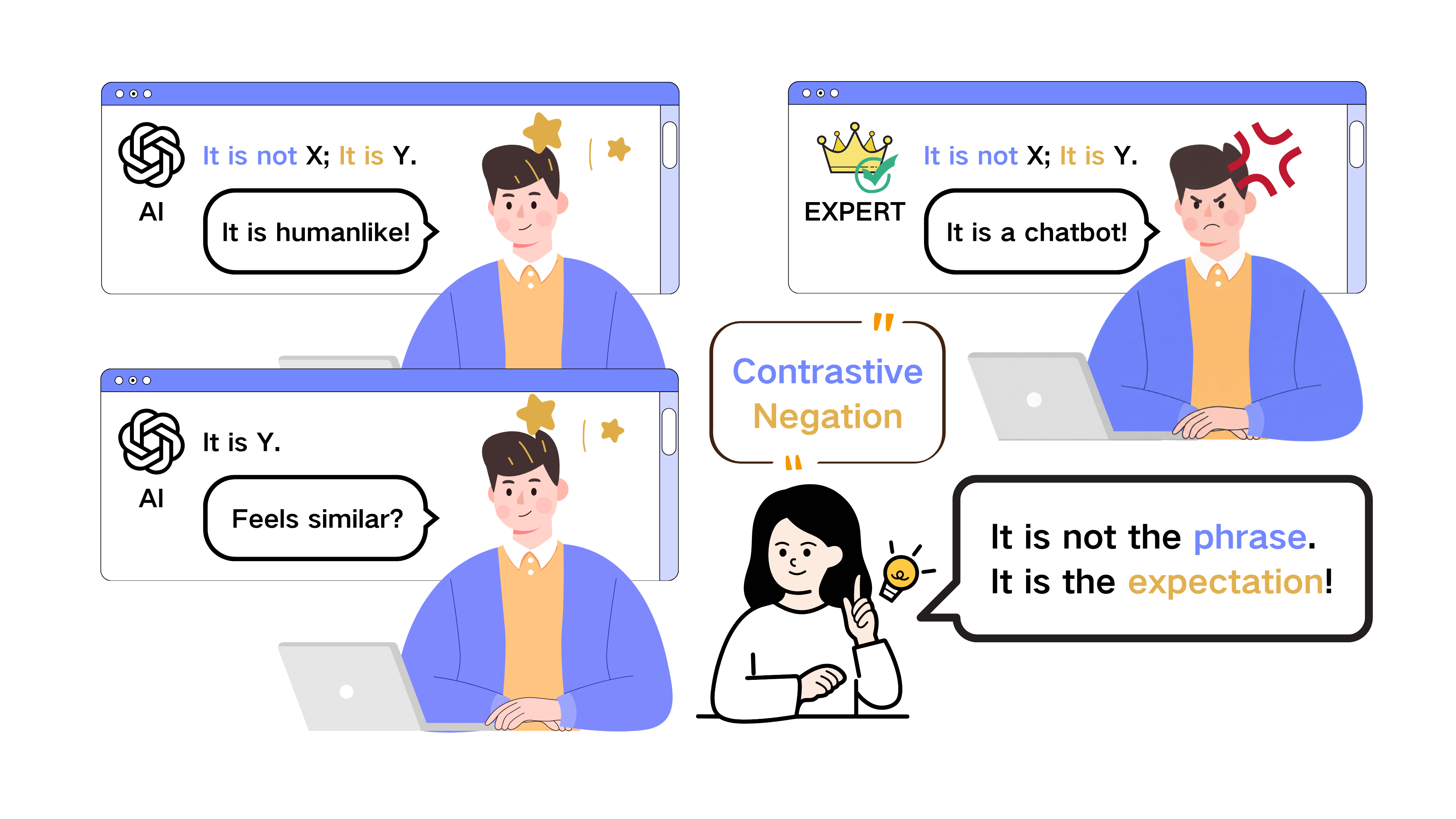}
  \caption{Conceptual overview of the study. Contrastive Negation denies a proposition X before asserting Y. The left panels contrast ``not X, but Y'' with a direct assertion of Y in the AI-disclosed frame; the right panel places the contrastive expression in the human-expected consultation frame. The illustrated reactions contrast response form and speaker expectations, motivating a further question about the position X introduced by the denial.}
  \label{fig:teaser}
  \Description{Three illustrated browser windows surround the words Contrastive Negation. Upper left, an AI-labelled response says It is not X; It is Y, and a smiling reader says It is humanlike. Lower left, an AI-labelled direct response says It is Y, with the question Feels similar. Upper right, an expert-labelled contrastive response accompanies a frustrated reader saying It is a chatbot. A final speech bubble reads It is not the phrase. It is the expectation. The expressions represent the motivating tension and do not depict frequencies or a tested causal mechanism.}
\end{teaserfigure}

\maketitle

\section{Introduction}
\label{sec:intro}
It is not rare; it is everywhere. It is not natural; it is
artificial. It is not subtle; it is obvious. And for some people,
\textit{it is not written by humans; it is written by AI.}

Large language models (LLMs) increasingly contribute to everyday and
scientific writing, with documented shifts in vocabulary
\cite{liang2024mapping,kobak2025delving} and distinctive grammatical and
rhetorical patterns~\cite{juzek2025does,reinhart2025humans}.
One conspicuous example is ``not X, but Y'' and related forms
(Figure~\ref{fig:teaser}). In conversational interfaces, such wording
communicates both an answer and an understanding of the user's situation.
With this expression, users may react to
three different things: the construction itself, the position X
attributed to them, and what they expected from the speaker.
The pattern has drawn media attention and
public debate. \emph{The Atlantic} called it ``the most famous
AI writing tic''~\cite{oremus2026atlantic}; Guokr included
it among the ``four great classics'' of AI writing habits~\cite{guokr2026}.
The \emph{Washington Post} found the related additive form ``not just X,
but Y'' in roughly 6\% of sampled July 2025 chats~\cite{merrill2025wapo}.

Public reactions are often negative. We collected and manually coded
237 Reddit comments and 462 comments under 21 related Rednote posts.
Around 160 Reddit comments and around 330 Rednote comments expressed
negative attitudes toward AI's use of the construction. These collections
characterize the debate motivating this study (see Ethics and Data
Usage). A recurring complaint concerns what AI chooses to deny: it rejects
something users never said or believed before supplying its own
explanation. Users respond, ``I never said that.''

The construction has accumulated labels such as \emph{negative parallelism}~\cite{oremus2026atlantic},
\emph{stylistic negation}~\cite{gonzales2026conversation}, and
``ChatGPTism''~\cite{berita2026}, although the construction long predates
LLMs. Linguistic research describes this family as \emph{Contrastive
Negation}~\cite{mccawley1991contrastive,horn1985metalinguistic,silvennoinen2017not};
we use the term for an explicit denial of one proposition (X) followed by the assertion of
an alternative (Y). Such contrasts can correct an idea under discussion
and clarify its interpretation~\cite{silvennoinen2017not}. Denying a concern
the user raised may reassure them, whereas the same denial can seem
puzzling when that concern never arose. Meanwhile, the form itself has
become a cue to suspected AI authorship in public
commentary~\cite{heritage2026guardian}.
Its conversational function and reputation as an AI signature may thus
pull judgments in different directions.

For designers of conversational AI, this tension raises a practical
question: when a reply feels formulaic or intrusive, should they revise
its wording, reconsider its assumptions about the user, or adjust the
interface's service promise?
Chatbot language and identity cues shape social presence and
anthropomorphism~\cite{araujo2018living,go2019humanizing}; feedback styles
involve trade-offs between politeness, engagement, and reactance
\cite{rhys2026polite}; and AI authorship labels can lower evaluations of
creative writing~\cite{raj2026artificial}. Contrastive Negation makes this question concrete by explicitly
introducing X to reject before presenting Y.

According to Silvennoinen's analysis, contrastive negation can correct
ideas active in the common ground~\cite{silvennoinen2017not}, while
experimental work shows that the processing of negation depends on its
pragmatic context~\cite{nieuwland2008truth}. These accounts suggest that
removing every contrast could also remove a useful clarification.
Our formative interviews (Section~\ref{sec:iv}) sharpen this distinction:
participants questioned denials of ideas they had never entertained and
contrasts between explanations that could both be true. They also
distinguished whether the user had explicitly mentioned X.
\emph{Expectability} asks: could a user plausibly have X in mind in
this situation? \emph{Compatibility} asks: can X and Y both be true?
We use \emph{conversational warrant} for the contextual basis for
introducing and denying X.

A further gap concerns who is expected to be speaking. Prior research
finds that introducing a chatbot as human can increase self-disclosure
and perceived comfort~\cite{warren2025knowledge}, whereas disclosing a
customer-service chatbot's identity does not uniformly change
anthropomorphism or social presence~\cite{van2024understanding}.
Our formative interviews likewise suggest that a phrase can seem
acceptable in expository text yet conspicuously AI-like in a personal
reply (Section~\ref{sec:derived}). For an expression associated with AI,
speaker expectations may thus matter both to how the response is received
and to whether its wording prompts scrutiny of authorship.
The cited work does not establish how such a writing cue is evaluated
when it conflicts with an interface's implied human identity.
We therefore compare an \emph{AI-disclosed frame}, which explicitly
identifies the respondent as AI, with a \emph{human-expected
frame}, whose interface implies a human interlocutor without explicitly
asserting one. The latter describes an expectation encouraged by the
interface; participants may still infer AI authorship. This comparison
examines how identical replies are received within different service
expectations.

These considerations motivate three research questions:
\begin{itemize}
  \item \textbf{RQ1:} Does the Contrastive Negation construction itself
    affect users' perceptions?
  \item \textbf{RQ2:} How do the expectability of X and its
    compatibility with the conclusion shape users' perceptions?
  \item \textbf{RQ3:} How do AI-disclosed and human-expected consultation
    frames change the perception of the same responses?
\end{itemize}

Seven formative interviews informed material construction and expert
review, followed by a pretest ($n=89$) and a supplementary check of
600 LLM responses. Two online experiments ($N=242$) spanned daily
factual QA and emotional support. Study A first examined response form,
comparing contrastive and direct replies while varying user mention
under AI disclosure. Study B then examined negated content and speaker
expectations, varying expectability and compatibility across frames. Outcomes
included perceptual ratings, response choices, and open-ended explanations.

Overall, Study A found no consistent evaluative or behavioral penalty
for the construction and a small
anthropomorphism increase. In Study B, autonomy-threat effects depended
on the property manipulated and the frame; expectability also increased
AI-disclosed acceptance. Among participants noticing expression
features, more identified the construction under human expectation;
participants' accounts also described unmet service expectations.
Frame effects varied by scenario, without a significant acceptance
difference. Inferred AI authorship within the human-expected
frame was associated with poorer evaluations.

For conversational interface research, this work provides an empirical
account of how users evaluate Contrastive Negation across response forms,
negated content, and interlocutor frames. Conversational warrant and
interlocutor expectations connect these findings to three design concerns:
grounding attributed user positions, aligning language with the interface's
service promise, and evaluating AI recognizability, response quality,
autonomy threat, and acceptance separately.

\section{Related Work}
\label{sec:related}

\subsection{Language and Social Evaluation in Human--AI Communication}
\label{sec:related-language}

Conversational systems are evaluated as information tools and social
partners through trust, satisfaction, engagement, and perceived
humanness~\cite{rapp2021human}. Interpersonal scripts apply to computers
\cite{nass2000machines}, and anthropomorphic cues shape social presence,
trust, and perceived humanness in explicitly artificial agents
\cite{li2023cues,cohn2024anthropomorphism}. Such judgments need not entail
believing the machine is human. Language provides evidence about both
an answer and the relationship its speaker offers, through wording,
organization, responsiveness, and tone.

HCI research consequently treats conversational style as a design variable. Identity,
interactivity, and linguistic cues shape humanness and persuasion
\cite{ischen2020here,araujo2018living,go2019humanizing}. Recent CHI studies
show that LLM rhetorical style affects critical thinking in debate
\cite{tanprasert2024debate}, while expressions of attitude, authority,
and reasoning style influence perceived personality and social qualities
\cite{genc2026bots}. Effects differ across outcomes: changes in trust
and empathy need not produce different donation decisions
\cite{genc2025pixels,genc2026bots}. Likewise, positive AI reframing can
improve critique acceptance without increasing revision effort
\cite{yang2025positive}.

Social fluency is not uniformly beneficial. Relational language can
feel awkward or manipulative when it exceeds the expected relationship
\cite{dharmaputri2026socially,bowman2024exploring}, and politeness can
reduce reactance while making feedback less engaging~\cite{rhys2026polite}.
These findings motivate examining affective reactions, social judgments,
and behavioral choices separately. 
Readers also combine opposing cues, weighting them differently across
judgments~\cite{anderson1981foundations}. Experiments show that
interactivity can compensate for sparse visual cues~\cite{go2019humanizing},
and verbal cues matter differently across avatar appearances
\cite{li2023cues}. A regular connective pattern might likewise appear
mechanical while organizing advice or acknowledging an emotional concern.
Its reputation as an AI marker need not determine every dimension of
response evaluation.

Generative AI adds authorship judgments to evaluations of fluency,
coherence, and usefulness~\cite{van2021human}. Aggregate vocabulary
shifts~\cite{liang2024mapping,kobak2025delving} and characteristic
grammatical patterns~\cite{juzek2025does,reinhart2025humans} provide
potential cues, but readers' authorship heuristics remain imperfect:
supposedly diagnostic features also occur in human writing
\cite{jakesch2023human}. Nevertheless, AI labels devalue identical
creative work~\cite{raj2026artificial}, and disclosure can reduce
perceived author trustworthiness and sincerity, especially in
interpersonal communication~\cite{nakano2026disclosure}. Recognizing
a stylistic regularity and evaluating its response are distinct:
a cue may suggest authorship without reducing usefulness, while a
source label can alter evaluation without changing the text.

Contrastive Negation joins an authorship heuristic to an established
rhetorical construction that rejects a proposition or formulation and
replaces it with another
\cite{mccawley1991contrastive,horn1985metalinguistic,silvennoinen2017not}.
It is neither unique to LLMs nor inherently a generation error. Abstract
dislike does not establish a penalty within a complete response or
distinguish reactions to a familiar pattern from reactions to rejecting
a particular stance. RQ1 compares contrastive and direct formulations
to examine this distinction.

\subsection{Conversational Warrant, Negation, and Autonomy}
\label{sec:related-expectations}

The basis for introducing X depends on common ground, what participants
treat as shared or available for the next move
\cite{grice1975logic,stalnaker2002common,clark1991grounding}. Unstated
information may be accommodated when it fits the discourse
\cite{lewis1979scorekeeping,stalnaker2002common}; comprehension connects
new information to this shared basis~\cite{haviland1974s,clark1991grounding}.
A denial is easier to interpret when its proposition is plausible in
context~\cite{wason1965contexts,nieuwland2008truth}. Conversational agents
face similar grounding problems: they can fall short of expected
understanding~\cite{luger2016expectations}, and LLMs use fewer
clarification and grounding acts than humans~\cite{shaikh2024grounding}.
An unspoken concern may be available from the situation; explicit
mention alone does not guarantee an appropriate response.

A factual denial rejects a state of affairs and evokes its
contradictory alternative~\cite{kaup2006negated}. A metalinguistic
reading instead rejects an expression, implication, or framing without
declaring X false~\cite{horn1985metalinguistic,carston1996metalinguistic}.
Such reframing may support users. Attribution theory links causal
explanations, including self-blame, to emotional responses
\cite{weiner1985attributional}; HCI studies show benefits from
reconsidering negative thoughts~\cite{sharma2024restructuring} and
positively reframing feedback~\cite{yang2025positive}. An alternative
perspective can help when it addresses a recognizable concern.

A correction's reception also depends on interlocutor and service
expectations. Expectancy Violations Theory explains how departures
from contextual, relational, and communicator expectations draw attention
and receive positive or negative evaluations
\cite{burgoon1978communication,burgoon1993interpersonal,burgoon2016application}.
Unexpected behavior is therefore not harmful by definition.
Human--agent research similarly shows that source and task expectations
shape evaluations~\cite{burgoon2016application,luger2016expectations,tan2025avatars}.
For example, generic support is judged more negatively when a chatbot
has been presented as an expert~\cite{rheu2024chatbot}, while humanlike
tutor representations invite expectations of personal understanding
that responses may fail to meet~\cite{tan2025avatars}.
Expectation-guided attention offers a complementary reason to examine
whether departures attract scrutiny~\cite{summerfield2009expectation}.
Applied here, these accounts suggest that the reception of a denial
depends on both its conversational context and its speaker.

A response that appears to determine the recipient's position may
elicit psychological reactance, resistance to a perceived restriction
of freedom~\cite{brehm1966theory,dillard2005nature}. We focus on
\emph{autonomy threat}, the appraisal of restricted judgment or choice,
rather than all emotional and cognitive components of reactance
\cite{dillard2005nature}. Forceful language can increase reactance
\cite{quick2008examining}, while preserving or restoring choice can
reduce it
\cite{carpenter2013meta,carpenter2016testing,miller2007psychological,reynolds2019role}.
In HCI, feedback styles affect reactance and engagement differently
\cite{rhys2026polite}, AI-assisted writing implicates control and
ownership~\cite{kadoma2024agency}, and positive reframing can improve
autonomy and acceptance~\cite{yang2025positive}.

We use \emph{conversational warrant} as an interpretive lens on user
mention, expectability, and compatibility (discussed in
Section~\ref{sec:discussion-rq2}). RQ2 tests expectability
and compatibility separately, with autonomy threat as a focal outcome.
Neither denotes usage quality: compatible reframing and incompatible
correction may each be appropriate.

\subsection{Interlocutor Expectations and Human--AI Framing}
\label{sec:related-framing}

Interlocutor expectations concern who is speaking and what attention
or service the interaction promises. Social-response and anthropomorphism accounts
explain how people apply human categories to computers
\cite{nass2000machines,epley2007seeing}. Names, avatars, language, and
agency labels can shape perceived humanness and trust
\cite{araujo2018living,go2019humanizing,cohn2024anthropomorphism,tan2025avatars}.
These cues also suggest standards for responsiveness and social
understanding~\cite{go2019humanizing,luger2016expectations,tan2025avatars}.
The relevant comparison is therefore relational as well as technical:
users judge an answer against what the presented interlocutor appears
able and expected to provide in that setting.

Raising a human baseline can create liabilities. Anthropomorphic
chatbots attract harsher blame after emotionally charged service
failures~\cite{crolic2022blame}, and humanlike robots can disappoint
when performance falls short~\cite{grazzini2023dashed}.
Conversational-agent studies likewise document gaps between expected
and experienced understanding~\cite{luger2016expectations,tan2025avatars};
attributing AI decisions to the system itself rather than external data
can increase perceived responsibility and reduce trust
\cite{pareek2025attributions}.
These findings suggest that the same language might seem adequate for
an AI yet generic relative to a human baseline, particularly where
support requires sensitivity and authenticity
\cite{bowman2024exploring,rheu2024chatbot}.

Identity disclosure has similarly conditional effects. Human identity
can facilitate self-disclosure~\cite{warren2025knowledge}, but chatbot
disclosure does not uniformly lower evaluations
\cite{van2024understanding}. It can reduce purchases
\cite{luo2019frontiers}, while AI authorship labels affect judgments of
creative work and interpersonal messages
\cite{raj2026artificial,nakano2026disclosure}.
Identity therefore supplies an interpretive frame whose effects depend
on the task, relationship, and outcome.
It may change the apparent effort or care behind a response as well as
beliefs about its origin~\cite{nakano2026disclosure}. This makes inferred
authorship especially relevant when the interface leaves identity implicit.

RQ3 compares identical responses in the AI-disclosed frame and the
human-expected frame, where an identity-verified consultation interface
encourages, without stating, a human expectation. We examine evaluations and perceived
anthropomorphism across frames, and the association between inferred
AI authorship and evaluation within the human-expected frame.

\section{Variables of This Study}
\label{sec:variables}

\subsection{Development of Independent Variables}
\label{sec:iv}

Despite widespread public discussion, little is known about which
features of Contrastive Negation shape readers' reactions. We conduct
formative interviews to identify factors to vary in our experiments.

\subsubsection{Method and Procedure}
\label{sec:interview-method}

We interview seven native Chinese-speaking experts (I1--I7), all PhD
candidates in computer science (2), artificial intelligence (3), or
social sciences (2), for 60--75 minutes each. Each expert reads a
different set of six Chinese texts written as, or resembling, replies
to questions. Using different sets broadens the material sampled and
helps identify factors that recur across texts. Human-written and AI-generated texts appear in random order
with authorship concealed; four texts per set contain the target
construction.\footnote{Our target is the Chinese form
\begin{CJK*}{UTF8}{gbsn}不是 X，而是 Y\end{CJK*}
(``not X, but Y'' / ``it is not X; it is Y''), prominent in Chinese
online discussion. Related additive English forms such as ``not just X,
but Y'' also appear in public discussion.}
The four stages are: (1) experts judge likely authorship and discuss
their reading experience without prompting about the construction;
(2) the interviewer highlights the construction and asks about its
role; (3) experts revise two texts as if publishing or sending their
own replies, explaining each edit; (4) experts discuss prior awareness
of public debate about the construction. Interviews are recorded and
transcribed with consent; each expert receives 60 RMB (approximately
US\$9). Using a general inductive approach~\cite{thomas2006inductive},
two authors independently code the transcripts for trigger cues,
interpretations, editing strategies, and contextual conditions, then
compare and refine the codes through regular discussions.

\subsubsection{Resulting Independent Variables}
\label{sec:derived}
Five features recur across interviews and are developed into
independent variables.
\begin{itemize}
  \item \emph{Compatibility (C; I2, I3, I6, I7)}\footnote{We abbreviate
    compatibility as C: C1 denotes compatible X and Y; C0 denotes
    incompatible X and Y.}: whether the negated proposition X
    contradicts the conclusion Y or could coexist with it. When X and
    Y are compatible, experts find the denial jarring and propose
    inclusive phrasing; as I2 puts it, \textit{``a human would just say
    that it is governed `by both external time and the body itself.'
    Why use `not X, but Y' here?''}
  \item \emph{Expectability (E; I1, I2, I3, I4, I6, I7)}\footnote{Likewise,
    E abbreviates expectability: E1 denotes an expectable X; E0 denotes
    an unexpectable X.}: whether X is something readers might plausibly
    consider or believe. Negating implausible or fabricated propositions
    is judged redundant or contrived; I3 remarks, \textit{``I never
    thought of it as a habit; it feels like a habit was fabricated out
    of nowhere.''}
  \item \emph{User mention of X (I2, I3, I4, I6, I7)}: whether the
    denied stance appears in the user's query. I6 values denial of
    his own assumption; I7 finds \textit{``he has not neglected you''}
    excessive when neglect was never suggested.
  \item \emph{Direct assertion as an alternative (I1, I2, I3, I5, I7)}:
    these five experts remove the negation clause or construction in
    at least one text, judging the meaning essentially unchanged.
    I2 would \textit{``delete the content in the first `not' clause''}
    because \textit{``it does not affect what follows.''} This motivates
    comparing the construction with direct assertion of Y.
  \item \emph{Scenario (I1, I3, I4, I5, I6, I7)}: the construction is
    tolerated in expository prose but can seem out of place, or even
    sarcastic, in conversational and emotionally supportive replies;
    I1 notes, \textit{``if this phrasing appeared in a textbook, I would
    not suspect AI, but as an answer to me, it feels very AI.''}
\end{itemize}

For example, our sleep materials fix Y as gradually adjusting sleep
before departure. X is \textit{getting enough sleep beforehand} (E1C1),
\textit{waiting until arrival to adjust} (E1C0),
\textit{checking sleep-aid reviews} (E0C1), or
\textit{staying awake for two or three days} (E0C0). These are our operationalized
combinations (Table~\ref{tab:materials}).

Blind authorship judgments and research on identity cues and disclosure
\cite{araujo2018living,go2019humanizing,raj2026artificial,nakano2026disclosure}
also motivate \emph{frame}: AI-disclosed versus human-expected
consultation. The latter encourages a human expectation without
explicitly asserting a human identity.
Interviewees describe mood, evaluation, awkwardness, and feeling
lectured to (\textit{``it provokes displeasure and rebuttal, as if trying
to tame the reader,''} I6), informing our dependent variables.

\subsection{Dependent Variables}
\label{sec:measures}
\label{sec:dv}

Two research traditions inform how readers' reactions to a
conversational agent's wording can be measured. Research on human--chatbot
interaction commonly assesses affective, evaluative, and relational
responses such as satisfaction, trust, and perceived humanness
\cite{rapp2021human,bowman2024exploring,genc2026bots}, whereas work on
human evaluation of generated text typically targets properties such as
clarity, coherence, and naturalness~\cite{van2021human,howcroft2020evaluation}.
Drawing on these traditions and the experiential themes in the
interviews (Section~\ref{sec:iv}), we select five constructs and adapt
their measures to our dialogue context (Table~\ref{tab:dv}).

Mood uses the four stability descriptors from the Two-Dimensional Mood
Scale (TDMS)~\cite{sakairi2013development}, with Chinese wording from
Shao et al.'s revision~\cite{shao2024tdms}. We use a seven-point response
format and average the direction-aligned items. Conversational
awkwardness is adapted from work on awkwardness in interactions
\cite{dharmaputri2026socially,luangrath2020should}; autonomy threat draws
on the threat-to-freedom component of psychological
reactance~\cite{dillard2005nature}; and anthropomorphism uses three
semantic-differential pairs~\cite{ischen2020here}. Overall evaluation
uses three generic semantic-differential items.

\begin{table*}[!tbp]
  \small
  \caption{All 18 items used for the five outcome constructs, translated
    from the Chinese experiment interface. R marks items reversed for
    the reported scores. All responses use seven points; anchors and
    shared prompts are specified below.}
  \label{tab:dv}
  \renewcommand{\arraystretch}{1.12}
  \begin{tabular}{@{}p{0.19\linewidth}p{0.54\linewidth}p{0.22\linewidth}@{}}
    \toprule
    Construct & Items and shared prompt & Scale source \\
    \midrule
    Mood (4) &
    \emph{How well do these words describe your current state?}\newline
    1. Relaxed and comfortable\newline
    2. Calm and composed\newline
    3. Irritated and restless (R)\newline
    4. Nervous and uneasy (R) &
    TDMS stability~\cite{sakairi2013development}; Chinese
    wording~\cite{shao2024tdms} \\
    \addlinespace
    Overall evaluation (3) &
    \emph{Overall, how would you evaluate this response?}\newline
    1. Very bad -- Very good\newline
    2. Very dissatisfied -- Very satisfied\newline
    3. Strongly dislike -- Strongly like &
    Generic semantic differentials \\
    \addlinespace
    Conversational\newline awkwardness (4) &
    1. This conversation flows smoothly and naturally. (R)\newline
    2. This conversation feels somewhat uncomfortable.\newline
    3. This conversation seems somewhat awkward.\newline
    4. I feel at ease in this conversation. (R) &
    Adapted from~\cite{dharmaputri2026socially,luangrath2020should} \\
    \addlinespace
    Autonomy threat (4) &
    1. This response seems to limit my room to interpret and judge
       for myself.\newline
    2. This response seems to make judgments for me.\newline
    3. This response seems to steer my understanding of this issue.\newline
    4. This response seems to try to make me accept its judgment. &
    Adapted from~\cite{dillard2005nature} \\
    \addlinespace
    Anthropomorphism (3) &
    \emph{Overall, I feel that this AI / this consultant is:}\newline
    1. Machine-like -- Human-like\newline
    2. Unnatural -- Natural\newline
    3. Artificial -- Lifelike &
    Semantic differentials~\cite{ischen2020here} \\
    \bottomrule
  \end{tabular}
  \par\smallskip
  \begin{minipage}{\linewidth}
    \footnotesize
    Mood anchors: 1 = does not describe my state at all,
    7 = describes my state very well; midpoint = neutral.
    Awkwardness and autonomy threat: 1 = strongly disagree,
    7 = strongly agree. For overall evaluation and anthropomorphism,
    1 and 7 correspond to the left and right endpoints shown.
    The anthropomorphism prompt uses ``this AI'' in the AI-disclosed
    frame and ``this consultant'' in the human-expected frame.
  \end{minipage}
\end{table*}

Construct scores are means of their constituent items, with two mood
items and two awkwardness items reverse-scored (Table~\ref{tab:dv}).
Internal consistency across the full sample ($N = 242$) is
$\alpha = .901$ for mood, $\alpha = .953$ for overall evaluation,
$\alpha = .896$ for conversational awkwardness, $\alpha = .897$ for
autonomy threat, and $\alpha = .896$ for anthropomorphism.
The behavioral outcome has three categories: accept, request a revision,
and abandon.


\subsection{Hypotheses}
\label{sec:hypotheses}

The literature and experts' explanations and edits motivate five
directional hypotheses.

\paragraph{H1 (RQ1, the construction itself).}
The construction's negative public reputation (Section~\ref{sec:intro})
and evidence that AI authorship information can lower evaluations
\cite{raj2026artificial,nakano2026disclosure} motivate an expected
penalty for this recognizable expression. Experts also describe
contrived negations and feelings of being lectured to (I3, I6).
We therefore predict that responses containing the construction will
produce less positive mood and overall evaluation, and greater
conversational awkwardness and autonomy threat, than direct responses.
The interviews also suggest a competing expectation: experts recognize
legitimate rhetorical uses, consistent with linguistic accounts of the
construction~\cite{mccawley1991contrastive,horn1985metalinguistic}.

\paragraph{H2a (RQ2, expectability).}
Denials are easier to interpret when the rejected proposition is
plausible in context~\cite{wason1965contexts,nieuwland2008truth}.
Rejecting a stance the user never considered may instead appear to
impose a judgment, connecting I3's and I7's concerns to threats to
freedom~\cite{dillard2005nature,quick2008examining}.
We predict that an unexpectable negation (E0) will produce greater
autonomy threat and lower evaluation than an expectable negation (E1).

\paragraph{H2b (RQ2, compatibility).}
Literal negation rules out X in favor of an incompatible alternative
\cite{kaup2006negated,mccawley1991contrastive}. In the interviews,
experts object to denying X when it can coexist with Y and propose
inclusive wording instead (I2, I3, I6, I7). Under this a priori
literal-contrast interpretation, we predict that an incompatible
negation (C0) will receive evaluations no lower than a compatible
negation (C1).

\paragraph{H3a (RQ3, framing and anthropomorphism).}
Identity and interface cues can increase perceived humanness
\cite{araujo2018living,go2019humanizing,cohn2024anthropomorphism}.
We predict higher perceived anthropomorphism in the human-expected
frame than in the AI-disclosed frame.

\paragraph{H3b (RQ3, attribution and evaluation).}
AI authorship disclosure can reduce evaluations of creative work and
interpersonal messages~\cite{raj2026artificial,nakano2026disclosure}.
Within the human-expected frame, we predict that the more strongly
participants judge a response to be AI-written, the less favorably
they will evaluate it.

\section{Methods}
\label{sec:method}

\subsection{Experimental Design}
\label{sec:design}

\begin{figure*}[!tbp]
  \centering
  \includegraphics[width=\linewidth]{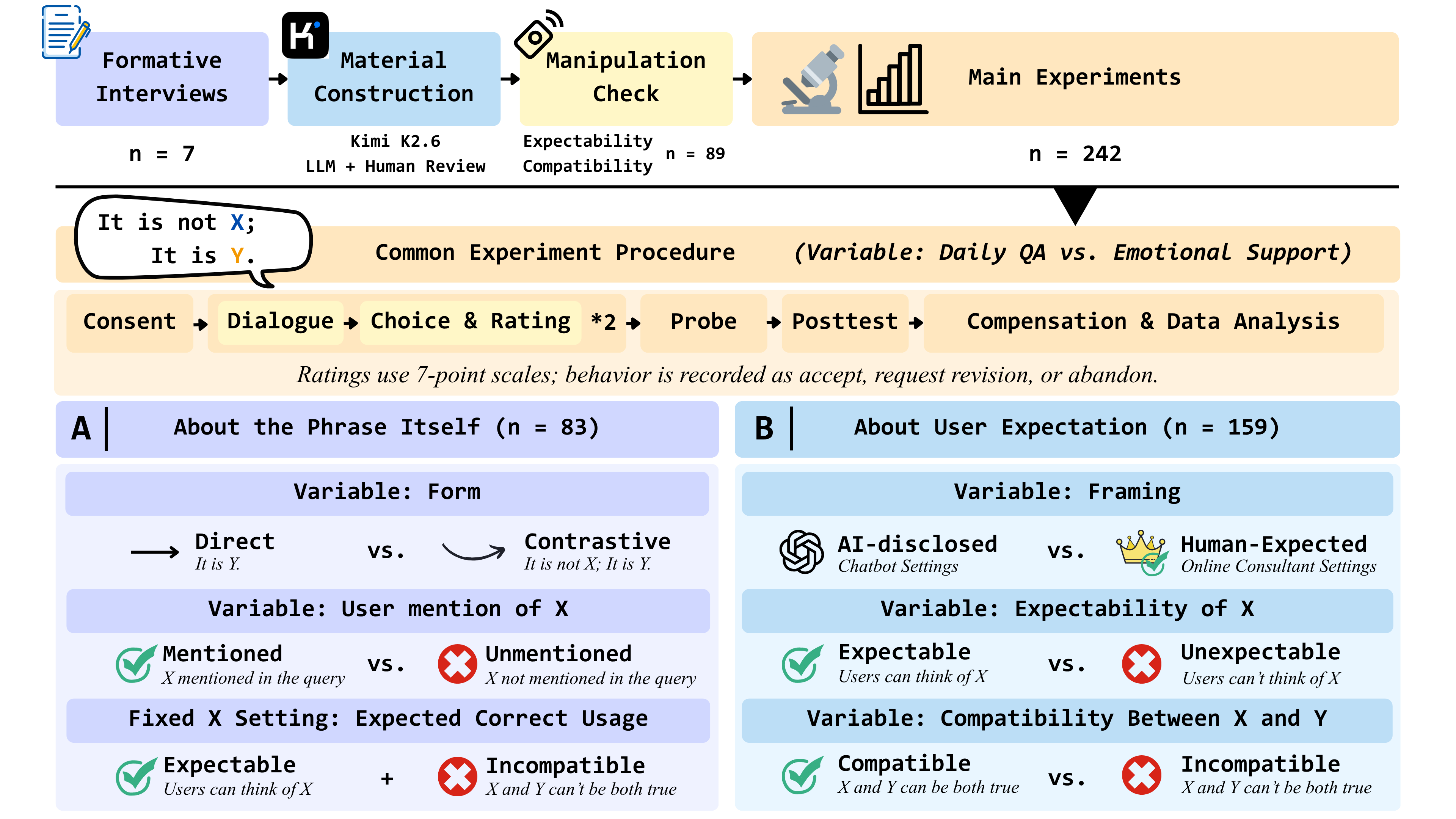}
  \caption{Research workflow and experimental design. Formative interviews ($n=7$), material construction, and a separate manipulation check ($n=89$) precede Study A ($n=83$) and Study B ($n=159$). Each main-study participant completes two dialogues, one daily factual QA and one emotional-support scenario, choosing accept, request revision, or abandon and providing ratings. Study A varies response form within participants and user mention between participants; all contrastive responses use expectable X incompatible with Y (E1C0). User mention denotes X present versus absent in the query. Study B varies interlocutor frame and expectability between participants, and compatibility within participants, using identical texts across frames. The schematic summarizes the common sequence; frame-specific measurement schedules are detailed in Section~\ref{sec:procedure}.}
  \label{fig:procedure}
  \Description{A workflow runs left to right from formative interviews through material construction and manipulation checking to the main experiments. The common sequence is consent, dialogue followed by choice and ratings repeated twice, a probe, posttest, and compensation and analysis. Two lower columns compare the experiments. Study A compares direct versus contrastive responses and X mentioned versus absent in the user query, while fixing the negated proposition as expectable and incompatible with the conclusion. Study B compares an AI assistant with a human-expected online consultant, expectable with unexpectable X, and compatible with incompatible X. The study-A user-mention row concerns whether X appears in the query, distinct from the X-Y compatibility manipulation.}
\end{figure*}

\begin{figure}[!htbp]
  \centering
  \includegraphics[width=0.5\linewidth]{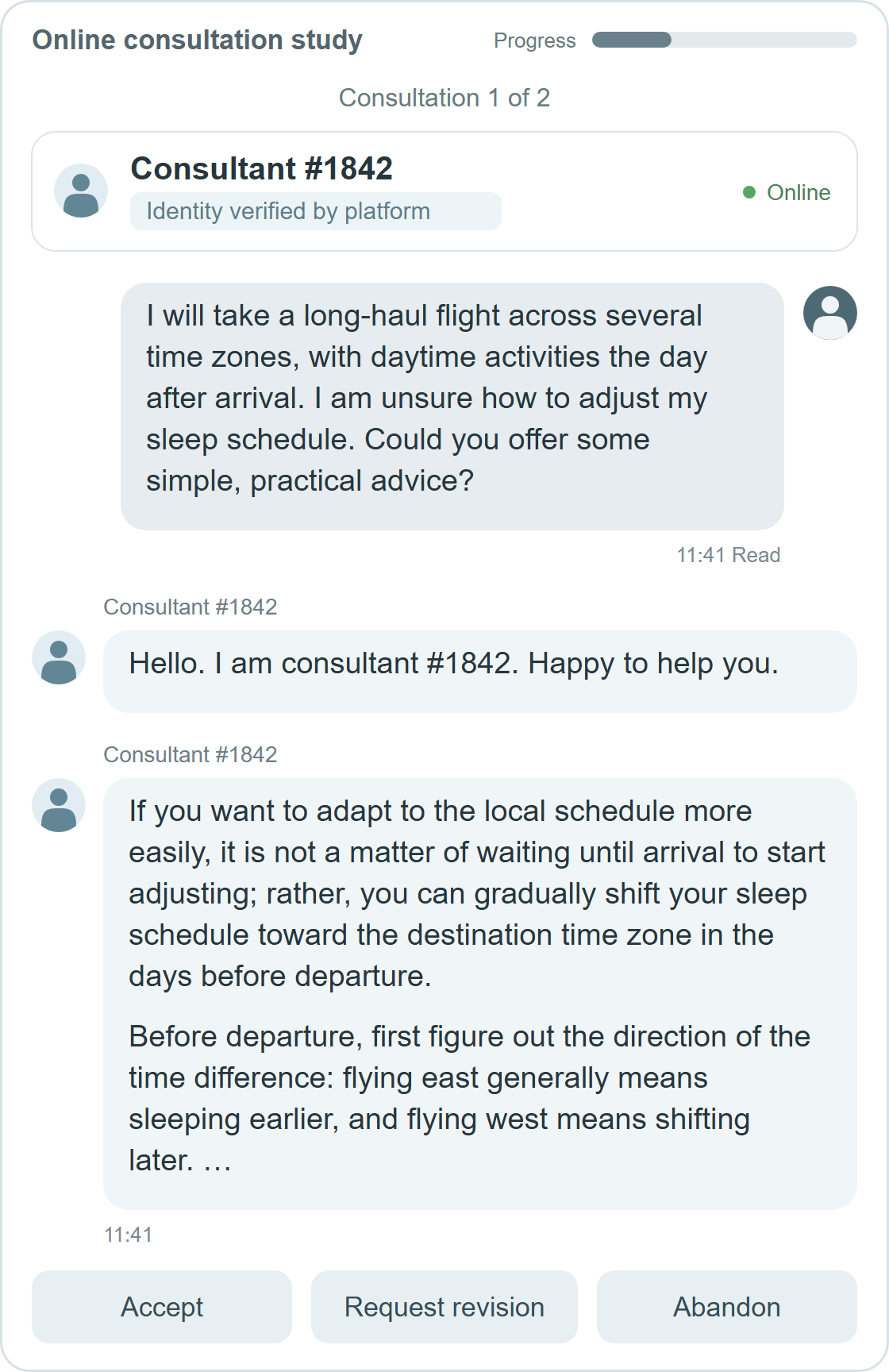}
  \caption{The simulated consultation interface (human-expected frame shown). Participants read the consultant's profile header (identity verified by the platform), sent their query, received a greeting and the response, and then chose Accept, Request revision, or Abandon before providing ratings. The AI-disclosed frame used the same layout with an AI-assistant header.}
  \label{fig:interface}
  \Description{A mobile-style chat window titled Online consultation study with a progress bar and the label Consultation 1 of 2. A header card shows Consultant number 1842, identity verified by platform, with a green Online indicator. The participant asks how to adjust sleep around a long-haul flight; the consultant greets them and replies with a contrastive-negation response beginning it is not a matter of waiting until arrival to start adjusting. Three buttons at the bottom read Accept, Request revision, and Abandon.}
\end{figure}

Figure~\ref{fig:procedure} summarizes two online experiments using shared
scenarios and base materials (Section~\ref{sec:materials}). Study A
examines response form (RQ1) and user mention (related to RQ2) under AI
disclosure. Study B varies expectability and compatibility (RQ2) across
AI-disclosed and human-expected consultation frames (RQ3; the consultation
interface is illustrated in Figure~\ref{fig:interface}).

\paragraph{Study A}
Study A uses a 2 (response form: direct vs. contrastive; within
participants) $\times$ 2 (user mention: X mentioned vs. not mentioned;
between participants) $\times$ 2 (scenario: daily factual QA vs.
emotional support; within participants) mixed design. Each participant
completes two simulated dialogues, one per scenario and response form,
with user mention held constant.
To compare response forms with a consistent type of negated content,
every contrastive X is expectable and incompatible with Y, meaning
that users could plausibly consider X, but X and Y are mutually
exclusive under our a priori operationalization. Study A compares
direct and contrastive responses within this E1C0 setting.

\paragraph{Study B}
Study B replies use Contrastive Negation, and neither query
mentions X. Its mixed design crosses 2 (frame: AI-disclosed vs.
human-expected; between participants) $\times$ 2 (expectability, E:
expectable vs. unexpectable; between participants) $\times$ 2
(compatibility, C: compatible vs. incompatible; within participants)
$\times$ 2 (scenario; within participants). Each participant completes
two dialogues, one per scenario and compatibility level, with E held
constant. Queries and replies are identical across frames; respondent
identity and accompanying interface cues differ. The human-expected
frame presents a paid, identity-verified consultant; measurement timing
also differs (Section~\ref{sec:procedure}).

\paragraph{Factor assignment and randomization}
User mention and E vary between participants to avoid revealing the
manipulation through repeated exposure; frame maintains a consistent
identity. Response form, C, and scenario vary within participants
to increase statistical power for detecting condition differences. Participants are randomly assigned to two user-mention conditions
in Study A or four frame/E combinations in Study B, with approximately
equal numbers of participants in each group. Pairings of scenario with response form (A) or C (B), and
presentation orders, are counterbalanced. Four response-body paraphrases
(Section~\ref{sec:materials}) are distributed evenly across participants.

\subsubsection{Material Construction and Validation}
\label{sec:materials}

Materials generated with Kimi K2.6~\cite{kimi2026k2} undergo six stages
of generation and screening, combining LLM ratings with researcher
review to select scenarios, conclusions Y, and candidate Xs.
We match query and response variants in wording and tone, retaining
four sets covering different topics and tasks. Three independent
experts (PhD candidates in psychology and HCI) rate E and C, assign Xs
to quadrants, and evaluate the base responses; researchers revise the
materials following their feedback. Appendix~\ref{app:materials}
details the generation and screening procedure.

To implement the scenario variable derived from our interviews, we
retain the two best-reviewed sets, covering daily factual QA (DQ;
adjusting sleep across time zones) and emotional support (ES;
returning to the classroom after years away). Each material consists
of a user query and a response whose first sentence carries the
manipulation, followed by advice or supportive elaboration.
We create five first-sentence variants: four versions of ``not X, but
rather Y'' combining E and C, and a direct statement of Y. Y remains
identical across variants, which are manually matched in length, tone,
politeness, and reading difficulty. The subsequent response body has
four parallel paraphrases shared across conditions to reduce
wording-specific effects; the manipulated first sentence remains
unchanged across paraphrases within each condition.
Table~\ref{tab:materials} presents the final scenarios,
conclusions, and X candidates.

\begin{table*}[!tbp]
  \small
  \caption{The two experimental scenarios, their conclusions Y, and the
    four quadrant X candidates (translated from Chinese).}
  \label{tab:materials}
  \begin{tabular}{p{0.46\linewidth}p{0.46\linewidth}}
    \toprule
    \textbf{Sleep across time zones (DQ)} & \textbf{Returning to the
    classroom (ES)} \\
    \midrule
    \emph{Scenario:} A user will take a long-haul flight across several
    time zones, with daytime activities scheduled the day after
    arrival, and asks how to adjust their sleep schedule. \emph{Y:}
    gradually shift the sleep schedule toward the destination time zone
    in the days before departure. &
    \emph{Scenario:} A user returns to school after years away, finds
    note-taking and understanding new concepts slower than classmates,
    and feels embarrassed and frustrated. \emph{Y:} readjusting to
    classroom learning takes time, and the previous state can always be
    gradually regained. \\
    \midrule
    E1C1: getting enough sleep in the days before departure &
    E1C1: unfamiliar content temporarily makes learning
    harder \\
    E1C0: waiting until arrival to start adjusting &
    E1C0: the previous learning state can never be recovered \\
    E0C1: checking reviews of well-known sleep aids in advance &
    E0C1: wondering how many words each key point deserves \\
    E0C0: staying awake for two or three days before departure &
    E0C0: the classroom layout prevents adults from adapting \\
    \bottomrule
  \end{tabular}
\end{table*}

\subsubsection{Pretest Manipulation Check}
\label{sec:manipcheck}

A separate pretest validates E and C; user mention and direct versus
contrastive form are self-evident manipulations.

We recruit 113 participants through the Chinese social media app
WeChat. Participants
provide electronic consent after reading the purpose, duration,
confidentiality, withdrawal rights, and compensation arrangements.
Twenty-four fail attention checks requiring instructed responses
(instructional manipulation checks~\cite{oppenheimer2009instructional}),
leaving 89
($M_{age} = 21.84$, $SD = 2.63$; 47 men, 36 women, and 6 who prefer
not to disclose gender). The institutional ethics committee approves
this voluntary, minimal-risk survey.

Participants read each scenario's query, which never mentions X,
complete a comprehension check, and rate one candidate X. Each scale averages three seven-point items assessing whether X
could naturally enter consideration or logically coexist with Y.
Appendix~\ref{app:pretest-items} gives all six items.
E varies between participants and C within participants, as in Study B.
Reliability is high (E: $\alpha=.98$; C: $\alpha=.97$).

We fit linear mixed models with random participant intercepts. Xs
designed as expectable are rated far more expectable ($M = 4.82$ vs.
$2.40$), $F(1, 153.6) = 124.56$, $p < .001$, partial $\eta^2 = .45$ (large effect), and Xs
designed as compatible are rated far more compatible ($M = 5.99$ vs.
$2.63$), $F(1, 170) = 227.80$, $p < .001$, partial $\eta^2 = .57$ (large effect). Simple
effects are significant and in the intended direction in both
scenarios (all $p < .001$, Holm-corrected). Both manipulations are
therefore successful.

\subsubsection{Supplementary Ecological Check}
\label{sec:llmgen}

Because the experimental materials are procedurally constructed, we
conduct a supplementary check that the construction and all four combinations of expectability and compatibility occur in ordinary model output. Across 600 single-turn
responses from qwen3.7-plus~\cite{qwen2026qwen37},
deepseek-v4-flash~\cite{xu2026deepseek}, and
mimo-v2.5-pro~\cite{xiaomi2026mimo}, pattern matching identifies 447
instances in 282 responses (47.0\%). Models use the construction equally
often whether or not the user mentions X (47.0\% in both cases), and
all four combinations occur. Appendix~\ref{app:ecological}
reports the collection and classification procedure and the full
counts.

\Needspace{8\baselineskip}
\subsection{Procedure}
\label{sec:procedure}

Study A and the AI-disclosed frame in Study B follow seven steps:
\begin{enumerate}
  \item \textbf{Consent and instructions.} Participants review requirements,
    procedure, and payment. Anonymized registration supports payment,
    prevents repeat participation, and permits interrupted-session resumption.
  \item \textbf{Pretest.} They complete the four-item AIAS-4 general
    attitudes toward AI scale~\cite{grassini2023development} on a
    ten-point response scale.
  \item \textbf{First dialogue.} Participants read the scenario query
    for 10 seconds and complete a comprehension check; an error adds
    another 10-second wait. They click to send the query; the response
    appears progressively, simulating streamed AI output.
    Fifteen seconds after its completion, they choose accept, request
    revision, or abandon. Three measurement pages follow: mood and
    overall evaluation; awkwardness and autonomy threat; anthropomorphism.
  \item \textbf{Second dialogue.} The same procedure presents the other
    scenario.
  \item \textbf{Comparison.} Both complete dialogues reappear.
    Participants choose their preferred dialogue and explain the
    differences influencing that choice.
  \item \textbf{Construct probe.} For one randomly selected dialogue
    and either awkwardness or autonomy threat (randomly selected),
    participants review their original item responses and explain them.
  \item \textbf{Posttest.} Participants complete three AI-text
    sensitivity items, report and describe any salient expression
    features, and answer a branching questionnaire (at most eight items)
    about awareness of the construction, impressions, exposure to
    discussion, and its influence on reading and writing.
\end{enumerate}

\paragraph{Presentation of the human-expected frame in Study B}
The scenarios, materials, and condition structure remain identical.
Drawing on humanlike, identity, and conversational
cues~\cite{araujo2018living,go2019humanizing}, we present an anonymous
consultant on a one-to-one online text consultation platform.
The dialogue interface displays a consultant identity plate, such as
\textit{``Consultant \#1842 $\cdot$ Identity verified by platform
$\cdot$ Online.''} The interaction simulates a human consultant's
workflow: matching a consultant, opening the session, marking the query
as read, showing a greeting and a ``typing'' indicator, and then
displaying the entire response at once to simulate human online chat.
References to ``AI'' in the measure instructions become ``consultant.''
The materials never explicitly state that the consultant is human;
the interface and interaction cues convey the implied identity.

\paragraph{Measurement schedule in the human-expected frame}
To avoid revealing the experiment's purpose, participants in the
human-expected frame complete anthropomorphism items after both
dialogues. They review each complete dialogue, rate its anthropomorphism,
and answer an additional Human--AI authorship item (``Who do you think
wrote this response?'', $1 =$ definitely a human consultant, $7 =$
definitely AI). AIAS-4 moves to the end of the posttest. However, the
difference between immediate and delayed anthropomorphism measurement
constrains the framing comparison (Section~\ref{sec:limitations}).

\subsection{Participants}
\label{sec:participants}

We recruited 276 volunteers through study links shared in WeChat
groups and forwarded by users, without directly inviting individuals.
After electronically signing informed consent, participants were
randomly assigned to Study A or Study B in a 1:2 ratio for a computer-only
experiment lasting approximately 15 minutes, with withdrawal permitted
at any time. Participants completing the procedure received 15 RMB
(approximately US\$2.24) if they passed quality screening and 5 RMB
(approximately US\$0.75) otherwise. The study protocol was approved by
the institutional ethics committee (Approval No. THU-04-2026-0229).

We excluded participants according to criteria specified before
analysis: (1) failure to complete the full
procedure ($n = 16$); (2) incorrect responses to at least two of four
instructional manipulation checks, which were embedded in the scales to
assess whether participants followed the instructions ($n = 13$)
\cite{oppenheimer2009instructional}; and (3) open-ended responses lacking substantive content,
responding off topic, or copying question definitions ($n = 5$).
Two authors independently applied these predefined criteria to all
open-ended responses and resolved disagreements through discussion.
The final sample comprised 242
participants ($M_{age} = 21.79$, $SD = 2.34$; 119 men, 120 women, and 3
who preferred not to disclose their gender): 83 in Study A and 159 in
Study B.

\subsection{Data Analysis}
\label{sec:analysis}

We analyze each construct score using linear mixed-effects models in R
with \texttt{lme4}~\cite{bates2015fitting} and
\texttt{lmerTest}~\cite{kuznetsova2017lmertest}. All models include a
random participant intercept and control for presentation order:
\texttt{scenario\_order} records which scenario appears first, and
\texttt{response\_form\_order} or \texttt{compatibility\_order} records
which level of the corresponding factor appears first.
For Study A, the model includes the full interaction among response
form, user mention, and scenario:

\begin{quote}
\footnotesize\texttt{outcome $\sim$ response\_form * user\_mention *\\
scenario + scenario\_order + response\_form\_order +\\
(1 $\mid$ participant\_id)}
\end{quote}

For Study B, the pooled model includes the full interaction among
frame, compatibility (C), expectability (E), and scenario:

\begin{quote}
\footnotesize\texttt{outcome $\sim$ frame * C * E *\\
scenario + scenario\_order + compatibility\_order +\\
(1 $\mid$ participant\_id)}
\end{quote}

We also fit a separate model within each Study B frame:

\begin{quote}
\footnotesize\texttt{outcome $\sim$ C * E * scenario +\\
scenario\_order + compatibility\_order +\\
(1 $\mid$ participant\_id)}
\end{quote}

With approximately 80 participants in Study A and in each Study B
frame, primary inferences concern main effects and two-way interactions;
reported three-way interactions are exploratory. Fixed effects are
evaluated with Type III tests and Satterthwaite degrees of freedom.
The response-form effect on mood, overall evaluation, awkwardness, and
autonomy threat tests H1 (RQ1). Within each Study B frame, the E effect
on autonomy threat and overall evaluation tests H2a, and the C effect on
overall evaluation tests H2b (RQ2). The pooled frame effect on
anthropomorphism tests H3a (RQ3). Other outcomes and interactions extend
these RQs beyond the directional hypotheses. Significant effects are
followed by estimated marginal mean comparisons using
\texttt{emmeans}~\cite{lenth2023emmeans}, with Holm-adjusted $p$
values~\cite{holm1979simple}.

Behavioral analyses supplement RQ1--RQ3 by testing whether response
form, user mention, expectability, compatibility, and frame affect
acceptance. With two dialogues per participant, we test only main
effects: Welch's $t$ tests compare participant-level acceptance
proportions across between-participant conditions~\cite{welch1947generalization},
and McNemar tests compare paired acceptance choices across
within-participant conditions~\cite{mcnemar1947note}. To test H3b (RQ3),
we estimate repeated-measures correlations between Human--AI authorship
judgments and construct scores within the human-expected
frame~\cite{bakdash2017repeated}.

Exploratory qualitative analysis contextualizes RQ1--RQ3 through
participants' recurring explanations. Following an inductive,
reflexive approach~\cite{braun2006using,braun2019reflecting}, two authors
first familiarize themselves with all responses and generate initial
codes while blind to experimental condition. The research team then
establishes a shared understanding of codes such as ``feeling
lectured,'' ``making decisions for me,'' and ``acknowledging feelings
before offering advice.'' The same authors code all responses in detail,
discuss disagreements in their dialogue context, merge related codes,
and jointly confirm the resulting organization. Because the analysis
treats coding as researcher interpretation, we do not calculate an
intercoder reliability coefficient.

\section{Results}
\label{sec:results}

Results distinguish response form (RQ1), negated content (RQ2), and
interlocutor expectations (RQ3), reporting primary tests, exploratory
interactions, behavior, and participants' explanations.
Table~\ref{tab:focal} reports
focal main-effect $p$ values; Appendix~\ref{app:model-tests} retains
all omnibus tests. We interpret partial
$\eta^2$ values of .01, .06, and .14 and Cohen's $d$ values of .2, .5,
and .8 as small, medium, and large~\cite{cohen2013statistical}.

\begin{table*}[!tbp]
  \caption{Focal main-effect $p$ values. Significant effects are bold;
    full omnibus tests are in Appendix~\ref{app:model-tests}.}
  \label{tab:focal}
  \centering
  \scriptsize
  \setlength{\tabcolsep}{3pt}
  \resizebox{\linewidth}{!}{%
  \begin{tabular}{lccccc}
    \toprule
    Effect & Mood & Evaluation & Awkwardness & Autonomy & Anthropomorphism \\
    \midrule
    Study A: form & .729 & .788 & .853 & .699 & \textbf{.033} \\
    AI-disclosed: expectability & .814 & .517 & .586 & .538 & .663 \\
    AI-disclosed: compatibility & .202 & .311 & .475 & \textbf{.035} & .676 \\
    Human-expected: expectability & .342 & .762 & .149 & \textbf{.023} & $.061^\dagger$ \\
    Human-expected: compatibility & .120 & .360 & .480 & .624 & $.537^\dagger$ \\
    Between frames: frame & .783 & .758 & .679 & .392 & $\mathbf{.005}^{\dagger}$ \\
    \bottomrule
  \end{tabular}}
  \par\raggedright\scriptsize
  $^\dagger$Anthropomorphism models produced singular fits.
\end{table*}

In the posttest, 79.8\% (193/242) report having previously noticed AI's
repeated use of the construction; 89.1\% of these participants ($n=172$)
have seen related online discussions. Prior impressions are negative
($M=3.45$, $SD=1.28$; $1=$ strongly dislike, $7=$ strongly appreciate).
Among those exposed to discussions, 56.4\% (97/172) report seeing them
multiple times. Participants report greater authorship suspicion after such
exposure ($M=5.70$, $SD=1.06$) while remaining willing to use the form
for clarification ($M=5.30$, $SD=1.37$; seven-point agreement scales).
Appendix~\ref{app:background} reports the detailed descriptive statistics.

\subsection{RQ1: Effect of the Construction}
\label{sec:studya}

\begin{figure*}[!tbp]
  \centering
  \includegraphics[width=\linewidth]{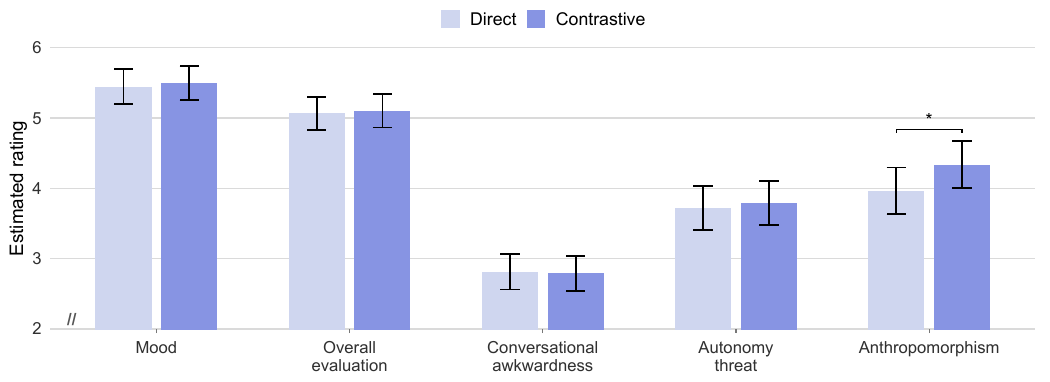}
  \caption{RQ1: ratings of direct and contrastive responses in Study A ($n=83$). Each pair shows direct responses on the left and contrastive responses on the right. Bars are estimated marginal means, averaged over user mention, scenario, and presentation order; error bars are pointwise 95\% confidence intervals. The 1--7 rating scale is displayed from 2 to 6; // marks the truncated axis. Higher awkwardness and autonomy threat are more negative. The bracket marks the Holm-adjusted anthropomorphism comparison ($*p<.05$; $p=.037$). The four predicted negative effects are not detected; nonsignificance does not establish equivalence. Contrastive responses use expectable X incompatible with Y (E1C0).}
  \label{fig:rq1-results}
  \Description{Five pairs of bars show mood, overall evaluation, conversational awkwardness, autonomy threat, and anthropomorphism. Each pair has the direct response on the left and contrastive response on the right. The vertical axis starts at 2 rather than zero, as indicated by a double slash, and ends at 6. Confidence intervals are retained in full. The first four pairs have similar estimated ratings. Anthropomorphism is approximately 3.96 for direct and 4.34 for contrastive responses; a single-star bracket indicates the corrected comparison. Cropped bar lengths do not represent ratios of the original ratings.}
\end{figure*}

Study A compares contrastive and direct responses while accounting for
user mention, with contrastive content fixed at E1C0. Prior exposure
resembles the full sample: 78.3\% (65/83) had noticed repeated AI use,
and their prior impression was negative ($M=3.34$, $SD=1.28$).
Figure~\ref{fig:rq1-results} shows the response-form comparison across the five outcome constructs.

\paragraph{Primary test of H1}
The response-form effect is nonsignificant for mood, overall evaluation,
awkwardness, and autonomy threat (Table~\ref{tab:focal}).
User mention and most interactions are also nonsignificant across the
constructs. The only significant effect of the construction occurs for
anthropomorphism, an outcome beyond H1's four predictions.
Responses containing ``not X, but Y'' are perceived as more humanlike,
$F(1,83) = 4.73$, $p = .033$, partial $\eta^2 = .054$, a small effect.
Anthropomorphism is higher for contrastive responses ($M = 4.34$,
$SE = 0.17$) than for direct responses ($M = 3.96$, $SE = 0.17$),
$\Delta = 0.37$, $t(87.2) = 2.12$, Holm-adjusted $p = .037$,
$d = 0.22$, a small effect. H1 is unsupported; the additional anthropomorphism effect favors the
construction. Nonsignificance does not establish equivalence.

\paragraph{Scenario and interaction effects}
Scenario also has a significant main effect on anthropomorphism,
$F(1,83) = 6.28$, $p = .014$, partial $\eta^2 = .070$, a medium effect.
Anthropomorphism is higher in the emotional support scenario
($M = 4.36$, $SE = 0.17$) than in the daily factual QA scenario
($M = 3.94$, $SE = 0.17$), $\Delta = 0.43$, $t(87.2) = 2.45$,
Holm-adjusted $p = .017$. The three-way interaction among response
form, user mention, and scenario is significant for conversational
awkwardness, $F(1,83) = 4.24$, $p = .043$, partial $\eta^2 = .049$, a
small effect. This interaction is exploratory: none of the pairwise
estimated marginal mean (EMM) comparisons remains significant after
Holm adjustment (minimum adjusted $p = .39$), so we do not interpret
its pattern further.

\paragraph{Behavioral outcomes}
Participants accept 74.7\% of responses (124/166), request revision for
24.7\%, and abandon one. Acceptance shows no significant difference by
response form (contrastive 72.3\% vs. direct 77.1\%; exact McNemar
$p = .57$), user mention (Welch's $t(79.4) = -0.59$, $p = .56$), or
scenario ($p = 1.00$). In the forced choice, 48 participants prefer the
contrastive round and 35 the direct round.

\paragraph{Participants' explanations}
Open-ended responses rarely foreground the construction. Among the 46
participants (55.4\%) who report noticing a salient feature of
expression, only nine explicitly identify the ``not X, but Y''
construction. Of the 83 explanations comparing the two rounds,
approximately half concern tone and emotional responsiveness (51\%),
approximately half concern the practical value of the advice (47\%),
and approximately one fifth mention an AI-like quality. Only four use
the construction explicitly as a basis for comparison. In the construct probes, none of the explanations
of conversational awkwardness (43 responses) or autonomy threat (36
responses) mention the construction. Some awkwardness accounts refer to tone or content, and some
autonomy-threat accounts question the certainty of the wording. For example, P31 criticizes the response for
\textit{``using expressions such as `it is because' rather than `it may be
because,' which feels rather categorical''}.

Identifying the construction does not necessarily lead to devaluation.
Only one of the nine participants identifying it evaluates it negatively;
four prefer the contrastive round and five the direct round. The critic,
P144, describes emphasis on connectives as machine-like and as influencing
their judgment, but accepts both responses. P130 identifies
the habitual AI style yet prefers the contrastive response for its
practical value. P74 calls the contrast unlike ordinary human language
while praising its gentler tone and acknowledgment of the user. Recognition, evaluation, and acceptance do not consistently
align even within individual accounts.

Salient features include mechanical qualities (39\%), clear structure
(22\%), and empathy (15\%). P47 associates connectives with AI: \textit{``AI usually uses
connectives such as `not ... but ...' and `on the contrary'.''} P86
describes a response containing the construction as \textit{``feeling
as though it was talking with me ... it felt like a real person,''}
illustrating the contrasting readings discussed in
Section~\ref{sec:discussion-rq1}.

\subsection{RQ2: Effects of Expectability and Compatibility}
\label{sec:studyb-use}

\begin{figure*}[!tbp]
  \centering
  \includegraphics[width=0.96\linewidth]{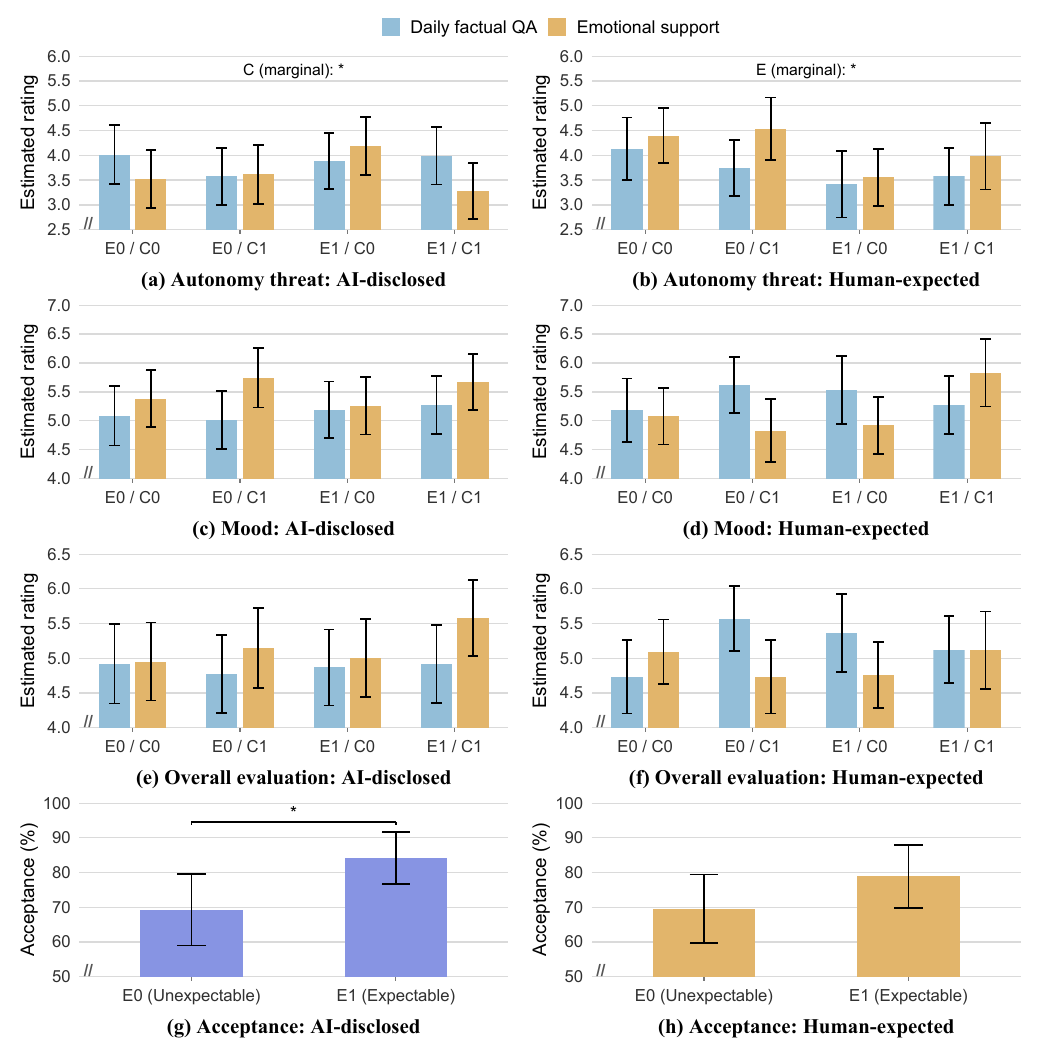}
  \caption{RQ2: properties of the negated proposition in Study B. Columns show AI-disclosed ($n=80$) and human-expected ($n=79$) frames. E0/E1 mean unexpectable/expectable X; C0/C1 mean X incompatible/compatible with Y. Panels (a--f) show estimated marginal means controlling presentation order: in each E/C pair, daily factual QA is left and emotional support right. Black error bars are pointwise 95\% confidence intervals. All ratings use 1--7 scales; higher autonomy threat is more negative, whereas higher mood and evaluation are more positive. Each row shares truncated axes (//): 2.5--6 for autonomy threat, 4--7 for mood, and 4--6.5 for evaluation. ``Marginal'' stars identify Holm-adjusted C or E comparisons averaged across the other factors; no individual cell comparison is marked. Scenario-dependent mood and evaluation patterns are exploratory. Panels (g, h) show participant-level acceptance means and t-based 95\% confidence intervals on shared 50--100\% axes. The bracket indicates the Welch comparison: E1 increases AI-disclosed acceptance from 69.2\% to 84.1\% ($*p<.05$); the human-expected comparison is nonsignificant.}
  \label{fig:rq2-results}
  \Description{Eight bar charts form four rows and two columns. Rows show autonomy threat, mood, overall evaluation, and acceptance. Left panels are AI-disclosed, right panels human-expected. In the first three rows, each of four E/C combinations contains a left factual-QA bar and a right emotional-support bar. Both panels in a row use identical cropped axes, marked with a double slash. Marginal C is starred in AI-disclosed autonomy threat and marginal E in human-expected autonomy threat; these labels do not test individual pairs of bars. No exploratory cell comparison is starred. The last row compares E0 and E1: acceptance is 69.2 versus 84.1 percent under AI disclosure, with a single-star bracket, and 69.5 versus 78.9 percent under human expectation, without a significant bracket. Cropped bar lengths do not represent ratios of the original ratings or probabilities.}
\end{figure*}

Study B varies E between participants and C within participants, using
contrastive responses throughout. Frame-specific models test the effects
(Section~\ref{sec:analysis}); Figure~\ref{fig:rq2-results} displays E/C
combinations by scenario and frame, alongside acceptance.

\paragraph{Primary tests: AI-disclosed frame ($n = 80$)}
Compatibility has a significant main effect on autonomy threat,
$F(1,80) = 4.58$, $p = .035$, partial $\eta^2 = .054$, a small effect.
Negating a compatible X produces lower autonomy threat
($M = 3.62$, $SE = 0.15$) than negating an incompatible X
($M = 3.90$, $SE = 0.15$), $\Delta = 0.28$, $t(84.2) = 2.09$,
Holm-adjusted $p = .040$, $d = 0.24$, a small effect.
The remaining main effects and
interactions are nonsignificant (Table~\ref{tab:focal}; full interactions in Appendix~\ref{app:model-tests}).

\paragraph{Primary tests: human-expected frame ($n = 79$)}
Expectability has a
significant main effect on autonomy threat, $F(1,79) = 5.37$, $p = .023$,
partial $\eta^2 = .064$, a medium effect. An unexpectable X produces
greater autonomy threat ($M = 4.20$, $SE = 0.18$) than an expectable X
($M = 3.63$, $SE = 0.18$), $\Delta = 0.57$, $t(85.5) = 2.23$,
Holm-adjusted $p = .029$, $d = 0.50$, a medium effect. H2a is therefore
supported only for autonomy threat in the human-expected frame.
H2b receives no clear support from overall evaluation. The significant
compatibility effect instead concerns autonomy threat in the
AI-disclosed frame, where C1 produces less threat than C0.

\paragraph{Exploratory scenario-dependent effects}
Under human expectation, C, E, and scenario interact for mood,
$F(1,79) = 4.36$, $p = .040$, partial $\eta^2 = .052$, a small effect,
and overall evaluation, $F(1,79) = 5.44$, $p = .022$, partial
$\eta^2 = .064$, a medium effect. These three-way
interactions are exploratory. No scenario-specific pairwise EMM
comparison survives Holm adjustment (minimum $p=.092$).
Supplementary Welch comparisons use smaller Holm families for each
outcome and scenario: one contains the two C1--C0 contrasts at E0 and
E1; another contains the two E1--E0 contrasts at C0 and C1.
Appendix~\ref{app:exploratory-comparisons} reports full statistics. At E1C1, emotional-support mood exceeds E1C0 by $\Delta = 0.92$,
$t(35.7) = 2.90$, Holm-adjusted $p = .013$, and E0C1 by
$\Delta = 1.02$, $t(28.4) = 2.85$, Holm-adjusted $p = .016$.
In daily factual QA, C1 improves evaluation under E0 by $\Delta = 0.86$,
$t(28.2) = 2.43$, Holm-adjusted $p = .043$. These follow-ups use different comparison families
from the nonsignificant EMM follow-ups above. The C1 evaluation advantage provides exploratory evidence against H2b;
the mood pattern extends the expectability account beyond H2a's
specified outcomes. These conditional patterns require confirmation.

\paragraph{Behavioral outcomes}
At the behavioral level, expectability affects acceptance in the AI-disclosed frame. An expectable X increases acceptance from 69.2\%
in the E0 condition to 84.1\% in the E1 condition, Welch's
$t(70.1) = 2.38$, $p = .020$, $d = 0.54$, a medium effect.
No significant compatibility effect is detected (exact McNemar $p = 1.00$). Neither factor
is significant in the human-expected frame (all $p$s $\geq .16$), where
the acceptance rate is 74.1\%. In the forced choice, 42 versus 38 participants prefer the
compatible versus incompatible response in the AI-disclosed frame;
the corresponding counts in the human-expected frame are 48 and 31.
This acceptance effect does not mirror all scale effects.

\paragraph{Participants' explanations}
Participants criticize rejecting options they neither expressed nor
anticipated ($n=22$, 13.8\%), yet sometimes accept the advice. Within the human-expected frame, all such complaints occur
under E0 (11/41, compared with none under E1), consistent with the main effect of
expectability. P99 writes, \textit{``The sentence `It is not about trying to get
as much sleep as possible several days in advance' feels unnecessary
and uncomfortable. I never said what I planned to do. I do not accept
this approach of first rejecting something and then offering advice''}. P235 describes it as a recurring
tendency: \textit{``AI tends to first assign you a view that is not your own and
then refute it ... there is a coldness that tries to disguise itself as
warmth''}. P289 illustrates acceptance despite this discomfort:
\textit{``It was making a judgment for me because it presupposed my
solution, `staying awake for two or three days before departure.'
However, the advice that followed was basically reasonable, so I
could still accept the response.''}

A second complaint concerns categorical or commanding language
that leaves no room for choice, echoing the autonomy-threat items
($n = 29$, 18.2\%). P271 writes, \textit{``The categorical phrasing,
`not ... but ...,' is quite obvious and feels somewhat arbitrary''}. In contrast, 20 participants praise choice-preserving language:
\textit{``Adding `if you would like' ... rather than making the decision
for me''} (P158).

Complaints about incompatible negations likewise concern assigned views.
Eleven complaints concern incompatible rounds (five in the AI-disclosed
frame and six in the human-expected frame), described as
\textit{``I never said that''} or \textit{``it made the decision for me.''}
Eight concern the two most implausible Xs (both unexpectable and
incompatible, E0C0). P87 writes, \textit{``I did not say that I was going
to stay awake for two or three days, but it said that I was.''} P219
similarly objects to introducing classroom layout in response to a
query about note-taking. Ten of the 11 complaints occur under E0;
the sole E1 complaint concerns negative wording (P99). Compatible Xs
are rarely criticized, apart from the irrelevant ``sleep aid'' in
daily factual QA (P277). Their concentration under E0 prevents isolating compatibility from
expectability (Section~\ref{sec:discussion-rq2}).

Fourteen participants (8.8\%) praise external attribution, all in
emotional support. P79 writes, \textit{``It made an external attribution, suggesting
that the problem lay with age and experience rather than my ability,
which felt very comforting''}. P220
summarizes the response as \textit{``first helping me see that the current
difficulty came from needing time rather than from a problem with my
ability, and then offering a solution''}. Positive accounts are confined to emotional support, while the two
types of complaint occur more often. These accounts suggest contextual
benefits without establishing a general ranking of appropriate use
(Section~\ref{sec:discussion-rq2}).

\subsection{RQ3: Interlocutor Framing and AI Perception}
\label{sec:studyb-frame}

\paragraph{Test of H3a: anthropomorphism under the two frames}
Posttest authorship judgments in the human-expected frame lean toward
AI ($M = 5.02$, $SD = 1.75$). Frame has a significant main effect on anthropomorphism,
$F(1,318) = 7.86$, $p = .005$, partial $\eta^2 = .024$, a small effect.
The EMM comparison yields $\Delta = 0.47$, $t(167.4) = 2.72$,
Holm-adjusted $p = .007$. Because the model produces a singular fit,
a Welch test of participant-level mean ratings provides a sensitivity
analysis~\cite{welch1947generalization}, with the same conclusion:
$\Delta = 0.48$, $t(150.8) = 2.79$, $p = .006$, 95\% CI $[0.14, 0.82]$. The same texts receive higher anthropomorphism ratings in the
AI-disclosed frame ($M = 4.18$, $SE = 0.12$) than in the human-expected
frame ($M = 3.71$, $SE = 0.12$). Frame has no significant main effect
on overall evaluation, $F(1,159) = 0.09$, $p = .76$. H3a is unsupported: anthropomorphism is lower under human expectation,
rather than higher as predicted, without a corresponding main effect
on liking. Different anthropomorphism measurement times limit this frame
comparison (Section~\ref{sec:limitations}).

\begin{figure*}[!tbp]
  \centering
  \includegraphics[width=\linewidth]{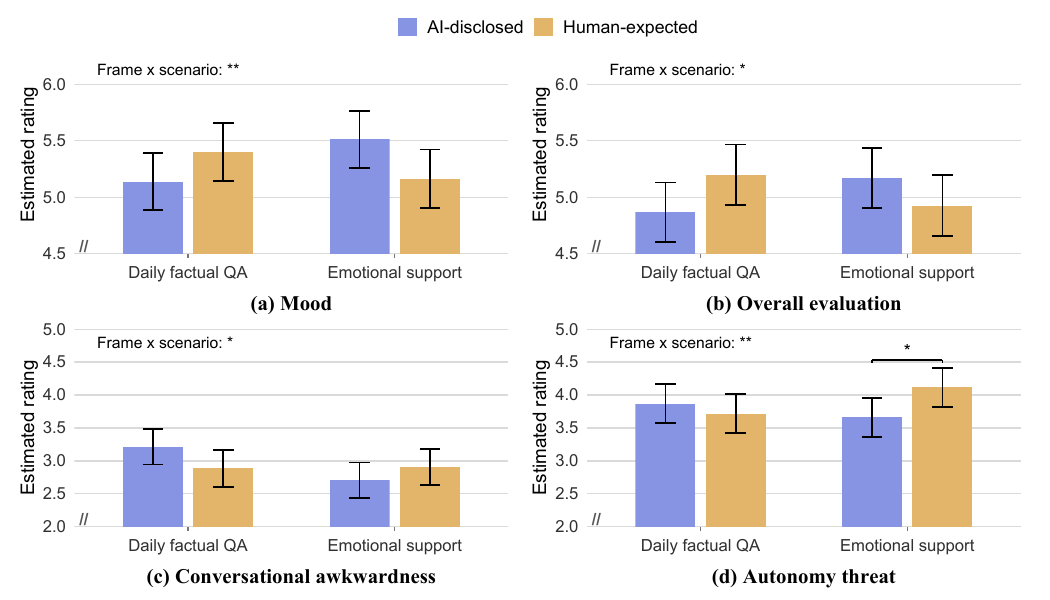}
  \caption{RQ3: interlocutor framing by scenario in Study B ($n=159$). Within each scenario, left bars show the AI-disclosed frame ($n=80$) and right bars the human-expected consultation frame ($n=79$), using identical texts. Bars are pooled-model estimated marginal means averaged over expectability, compatibility, and presentation order; error bars are pointwise 95\% confidence intervals. Ratings use 1--7 scales. Truncated axes (//) are identical within each row: 4.5--6.25 above and 2--5 below. Higher mood and evaluation are more positive; higher awkwardness and autonomy threat are more negative. Panel annotations indicate Type III frame-by-scenario interactions ($*p<.05$, $**p<.01$), not individual frame comparisons. The single bracket marks the only Holm-significant between-frame comparison: greater autonomy threat under human-expected emotional support ($\Delta=0.46$, $p=.033$).}
  \label{fig:rq3-results}
  \Description{Four grouped bar charts show mood and overall evaluation in the top row, and awkwardness and autonomy threat in the bottom row. Every scenario has an AI-disclosed bar on the left and a human-expected bar on the right. Axes are cropped, with matching ranges within each row and a double-slash marker. From factual QA to emotional support, AI-disclosed mood and evaluation increase whereas human-expected ratings decrease. AI-disclosed awkwardness decreases, while human-expected awkwardness is nearly flat. Autonomy threat decreases slightly under AI disclosure and increases under human expectation. Interaction annotations are two stars for mood and autonomy threat, one star for evaluation and awkwardness. A separate single-star bracket compares the two emotional-support autonomy bars. Bar lengths above the cropped baseline should not be read as ratios.}
\end{figure*}

\paragraph{Frame-dependent scenario effects}
Figure~\ref{fig:rq3-results} visualizes the frame-by-scenario interactions.
Within the AI-disclosed frame, responses in the emotional support scenario
are received more favorably. Scenario has significant main effects on
mood, $F(1,80) = 6.23$, $p = .015$, partial $\eta^2 = .072$, a medium
effect; conversational awkwardness, $F(1,80) = 11.93$, $p < .001$,
partial $\eta^2 = .13$, a medium effect; and anthropomorphism,
$F(1,80) = 16.48$, $p < .001$, partial $\eta^2 = .17$, a large effect.
In the emotional support scenario, mood is more positive
(EMM $\Delta = +0.37$, $t(84.2) = 2.43$, Holm-adjusted $p = .017$),
conversational awkwardness is lower ($\Delta = -0.51$,
$t(84.2) = -3.37$, Holm-adjusted $p = .001$), and anthropomorphism is
higher ($\Delta = +0.70$, $t(84.2) = 3.96$, Holm-adjusted $p < .001$).

Under the human-expected frame, the advantage of the same texts
disappears and in some cases reverses. The interaction between frame
and scenario is significant for mood, $F(1,159) = 9.17$, $p = .003$,
partial $\eta^2 = .055$; overall evaluation, $F(1,159) = 6.19$,
$p = .014$, partial $\eta^2 = .037$; conversational awkwardness,
$F(1,159) = 5.30$, $p = .023$, partial $\eta^2 = .032$; and autonomy
threat, $F(1,159) = 7.95$, $p = .005$, partial $\eta^2 = .048$. All are
small effects. The only significant between-frame EMM comparison after Holm
adjustment is higher autonomy threat in the human-expected frame
than in the AI-disclosed frame for emotional support, $\Delta = +0.46$,
$t(281.7) = 2.14$, Holm-adjusted $p = .033$, $d = 0.33$, a small effect.
 Within the human-expected frame, autonomy
threat is also higher in the emotional support scenario than in the
daily factual QA scenario, $F(1,79) = 5.46$, $p = .022$, partial
$\eta^2 = .065$; EMM $\Delta = +0.40$, $t(83.2) = 2.28$,
Holm-adjusted $p = .025$. The AI-disclosed emotional-support advantage is absent under human
expectation, where autonomy threat is greater.

Frame also interacts with expectability for autonomy threat,
$F(1,159) = 4.41$, $p = .037$, partial $\eta^2 = .027$, a small effect,
but no pairwise EMM comparison among the four cells survives Holm
adjustment (minimum adjusted $p = .14$).

\paragraph{AI attribution and H3b}
Within the human-expected frame, repeated-measures correlations
(Section~\ref{sec:analysis}) associate stronger AI-authorship judgments with lower overall evaluation ($r = -.48$),
less positive mood ($r = -.45$), greater conversational awkwardness
($r = .50$), and greater autonomy threat ($r = .33$), all $p$s
$\leq .003$. These associations provide correlational support for H3b. The Human--AI judgment has its strongest association with
the anthropomorphism scale ($r = -.83$), consistent with the measures'
conceptual overlap. As a supplementary analysis, we examine Human--AI judgments across
E/C combinations within the human-expected frame. No condition effect
is significant (all $p$s $\geq .16$). The lowest mean is E1C1
($M = 4.66$), and the highest is E0C1 ($M = 5.24$).

\paragraph{Behavioral outcomes}
Acceptance rates do not differ significantly between the AI-disclosed
and human-expected frames (76.9\% vs. 74.1\%; Welch's
$t(156.6) = 0.61$, $p = .54$); abandonment does not exceed 3.8\% in
either frame.

\paragraph{Participants' explanations}
Approximately ten participants in the human-expected frame (12.7\%)
explicitly say
the responses fall short of expectations. P199 writes,
\textit{``Overall, it feels far too much like AI and is completely
inadequate for a paid consultation''}. P289 calls the consultant
\textit{``not as good as asking a free AI myself''}. Expectations
also concern the relationship: P248 prefers real people, friends, or
family for emotional comfort and expects consultation to provide
methods. Approximately ten participants explain ratings through descriptions
such as ``AI flavor'' (P266), ``mechanical'' (P196), or
``pseudo-human feel'' (P262).

Participants also interpret the same reassurance differently under
the two frames. In Study A, P86 describes the response's reassurance as
\textit{``feeling as though it was talking with me ... it felt like a
real person.''} In the human-expected frame, approximately ten
participants (12.7\%) instead
describe reassurance and emotional expression as deliberate,
templated, or unlike a human response. P236 writes that it \textit{``reassures
emotions in a very templated way, for example by saying `precisely'.''}
P207 states, \textit{``All of the emotional feedback is positive,
which actually makes it feel less human.''} Section~\ref{sec:discussion-rq3}
discusses possible explanations for these contrasting interpretations.

Participants in the human-expected frame also spontaneously
scrutinize the respondent's identity. Among participants who report
noticing a salient feature of expression, 19.6\% (9/46) in Study A,
30.2\% (16/53) in the Study B AI-disclosed frame, and 51.0\% (25/49) in the
human-expected frame identify the construction. Although cross-study comparisons differ in construction exposure,
Study B holds materials and the E/C design constant across frames.
We examine its between-frame differences using exploratory,
two-sided Fisher's exact tests~\cite{fisher1922interpretation}.
The
proportion identifying the construction is higher in the human-expected frame than in the AI-disclosed frame (51.0\% vs. 30.2\%, Fisher's exact
$p = .043$), while the proportion reporting that they noticed any
salient feature of expression does not differ significantly between the
groups (66.2\%, 53/80, vs. 62.0\%, 49/79, $p = .62$).

Scrutiny under human expectation also extends to other verbal habits.
P248 writes, \textit{``The first speaker seemed more like AI because it
had no verbal tics, while the second used many colloquial expressions''}.
Approximately eight human-expected participants explicitly mention the
construction when explaining ratings, compared with none in Study A.
P201 writes, \textit{``The first sentence of the response always uses
the `not ... but ...' construction, which feels extremely machine-like''}.
These accounts connect construction identification with authorship
attribution and evaluation without establishing a causal sequence.

\Needspace{8\baselineskip}
\section{Discussion}
\label{sec:discussion}

Recognizable AI writing raises three design concerns: the expression,
the position it attributes to the user, and expectations surrounding
the speaker. Our findings connect these concerns to response evaluation
and the interface's service promise. The following theories help
interpret these patterns.

\subsection{Surface Stigma versus Interactional Effect (RQ1)}
\label{sec:discussion-rq1}

\paragraph{Recognition and response quality}
Study A finds no consistent evaluative or behavioral penalty despite
participants' familiarity and negative prior attitudes. This does not
support the assumption that a publicly stigmatized expression necessarily
impairs an interaction. Authorship heuristics and disclosure can shape
source judgments and evaluations
\cite{jakesch2023human,raj2026artificial,nakano2026disclosure}, but these
relationships need not extend to every AI-associated form within a
response. P130 recognizes habitual AI style yet prefers the contrastive
reply for its practical value; P144 criticizes machine-like connectives
but accepts both replies. These accounts show how usefulness can remain
a criterion for choice even when style informs authorship judgments.
Similarly, polite chatbot language can feel caring or condescending,
and feedback can engage users while eliciting reactance
\cite{bowman2024exploring,rhys2026polite}. Recognizing a writing habit
does not settle whether its use feels responsive or intrusive.

\paragraph{Competing stylistic and social cues}
The small anthropomorphism increase may reflect competing cues.
Participants describe both mechanical structure and thoughtful
acknowledgment. Linguistic heuristics inform authorship judgments
\cite{jakesch2023human}, while social cues elicit interpersonal responses
to machines~\cite{nass2000machines,araujo2018living,li2023cues}.
Information-integration theory~\cite{anderson1981foundations} and chatbot
studies~\cite{go2019humanizing,li2023cues} suggest that cues can combine
with different weights across judgments, allowing perceived formulaicity
to coexist with attentiveness.
Within Study A's fixed expectable, incompatible content, the findings
provide no evidence that removing the form reliably improves responses;
equivalence and cumulative exposure remain open questions. RQ2 examines the conversational basis for interpreting the
same form.

\subsection{Conversational Warrant and Autonomy (RQ2)}
\label{sec:discussion-rq2}

\paragraph{Negation attributes a conversational position}
Presenting \textit{not X} makes X relevant enough to reject
\cite{stalnaker2002common,horn1985metalinguistic}. Objections such as
\textit{I never said that} concern this attribution. Unstated material
can enter common ground through accommodation and inference
\cite{lewis1979scorekeeping,haviland1974s}. Drawing on these accounts
and participants' explanations, we use \emph{conversational warrant}
to interpret the basis for introducing a particular belief or plan.
User mention supplies an explicit conversational source; expectability
concerns whether an unstated X could plausibly be considered. Compatibility
concerns the relation between X and Y, helping distinguish what the
denial corrects from its basis for introducing X.

\paragraph{Expectability and threat to freedom}
Unexpectable Xs increase autonomy threat under human expectation,
where complaints about unexpected negation likewise concentrate under
E0. Presupposing an unentertained belief can appear to determine the
recipient's position, consistent with reactance to freedom-threatening
language~\cite{brehm1966theory,dillard2005nature,quick2008examining}.
Praise for \textit{if you would like} resonates with freedom restoration
\cite{carpenter2016testing}. Read together, these findings suggest that preserving choice involves
both the wording of advice and the assumptions about the recipient that
precede it. A response can leave the final decision open while still
assigning users a belief they do not recognize as their own.
Expectability also increases acceptance under AI disclosure, where
autonomy-threat ratings do not show the same effect
(Section~\ref{sec:studyb-use}), suggesting that the two outcomes capture
different aspects of the response. These accounts connect freedom-supportive wording
\cite{carpenter2013meta,miller2007psychological,reynolds2019role} and
chatbot reactance research~\cite{rhys2026polite} to the content
attributed to users.

\paragraph{Compatibility and metalinguistic correction}
Compatible Xs lower autonomy threat under AI disclosure; exploratory
daily factual QA comparisons favor C1 for evaluation under E0,
contrary to H2b. Metalinguistic correction offers a possible account:
negation can revise a formulation without declaring its content false
\cite{horn1985metalinguistic,carston1996metalinguistic}. When X and Y
can coexist, the denial may redirect explanatory emphasis toward Y,
making the contrast a reframing of the problem. Its reception also
depends on whether X could plausibly have been considered
\cite{wason1965contexts}: complaints about incompatible rounds overlap
heavily with low expectability (Section~\ref{sec:studyb-use}). This overlap
leaves compatibility's role in those complaints unresolved. Participants'
accounts of reassurance illustrate how reframing can nevertheless be useful.

\paragraph{A positive boundary in emotional support}
Participants praise contrastive responses that relocate blame from
personal ability to external circumstances. Attribution theory explains
why changing the perceived cause of a difficulty may alter emotional
responses~\cite{weiner1985attributional}. Expectancy violations theory
and research on contingent chatbot support also provide a basis for
understanding favorable reassurance~\cite{burgoon1978communication,rheu2024chatbot}.
The potential benefit concerns how a difficulty is framed in a specific
supportive exchange, rather than compatibility alone.
Exploratory emotional-support comparisons likewise favor E1C1 for mood. A supportive reply may still assume
what needs reassuring: conversational warrant brings that assumption
into evaluation alongside fluency, politeness, and emotional tone.

\subsection{Interlocutor Expectations and Scrutiny (RQ3)}
\label{sec:discussion-rq3}

\paragraph{Identity and relational expectations}
Participants describe reassurance as humanlike under AI disclosure but
templated under human expectation. Complaints about paid,
identity-verified consultation invoke a service standard: replies should
offer attention beyond what free AI already provides. Expectancy
violations theory relates evaluation to communicator expectations
\cite{burgoon1993interpersonal,rheu2024chatbot}. Applying human categories
supplies human standards~\cite{epley2007seeing}, potentially producing
disappointment when anthropomorphic systems fall short
\cite{crolic2022blame,grazzini2023dashed}. This account helps interpret
the frame-dependent scenario patterns: emotional-support advantages in
mood and awkwardness under AI disclosure are absent under human
expectation, while emotional-support autonomy threat is higher under
human expectation. Together, these observations connect identity and
conversational cues~\cite{araujo2018living,go2019humanizing} to contextual
interpretations of support~\cite{bowman2024exploring,rheu2024chatbot}.

\paragraph{Expectation-guided scrutiny and AI attribution}
These service expectations may also make familiar AI wording diagnostic
when users evaluate an implied human identity. Among participants noticing
an expression feature, more identify the construction under human
expectation; overall feature noticing does not differ significantly.
Expectation-guided perceptual selection~\cite{summerfield2009expectation}
and authorship heuristics~\cite{jakesch2023human} offer a possible account
of this selective scrutiny. Stronger AI-authorship judgments also
accompany poorer evaluations and discomfort, a correlational association
under H3b. Complaints about paying for AI-like advice connect it to
service expectations, extending research on authorship, sincerity, and
effort~\cite{raj2026artificial,nakano2026disclosure} to spontaneously
inferred authorship. For conversational interfaces, AI-like wording may
thus enter judgments of whether a service delivers the attention its
presentation invites users to expect. Separately manipulating service
expectations and identity labels could test this explanation.

\paragraph{Perception and behavioral acceptance}
Acceptance does not differ significantly between frames. P289 supplies
a concrete reason why discomfort can coexist with acceptance: the
response presupposes a position, yet its subsequent advice remains useful.
Related CHI studies report perceptual changes without corresponding
donation effects~\cite{genc2025pixels,genc2026bots}. Together, these findings
motivate assessing identity judgments, relational evaluations, and
behavior separately, since users may weigh practical value differently
when deciding whether to accept a reply.

\subsection{Implications for HCI Research and Design}
\label{sec:design-imp}

The findings inform three proposals concerning attributed user positions,
service expectations, and evaluation targets. Their effectiveness
requires testing in live systems.

\paragraph{Check the conversational basis for X}
Socially fluent wording can feel supportive or constraining
\cite{bowman2024exploring,rhys2026polite}. A concrete review question
is what supports the belief or intention attributed to the recipient.
For Contrastive Negation, trace X to the user's words or a plausible
contextual inference. For example, in our materials, denying that
classroom layout causes note-taking difficulty introduces a concern
the user may never have entertained.
Reframing an expressed fear about ability instead has an identifiable
conversational basis. This review applies to the assumption behind a
correction as well as its surface politeness.
When the basis is uncertain, candidate revisions include stating Y
directly, presenting X as a possibility, or asking for clarification.
Choice-preserving wording can complement this review
\cite{carpenter2016testing,miller2007psychological}. Systems that summarize
concerns or reframe difficulties could also let users correct their
interpretations, making attributed positions contestable.

\paragraph{Align identity framing with interactional expectations}
Identity and language jointly shape social perceptions
\cite{araujo2018living,go2019humanizing}; unmet expectations and perceived
loss of sincerity can undermine evaluations
\cite{crolic2022blame,nakano2026disclosure}. Designers of AI-assisted
consultation should assess replies within the intended service
presentation. Identity verification, consultant labels, and payment
cues may promise personal attention that generic reassurance fails to
deliver. Holding replies constant across candidate presentations, and
asking participants what they expected, can reveal mismatches among
disclosure, language, and service promises. Including factual advice and
emotional support can expose contextual differences concealed by a
single aggregate evaluation.

\paragraph{Prioritize targeted quality control over global suppression}
Study A provides no evidence that construction removal reliably improves
evaluation or acceptance. Authorship heuristics can mislead
\cite{jakesch2023human}, and linguistic changes can affect perceptions
and decisions differently~\cite{genc2025pixels,genc2026bots}.
Compare removal with revisions retaining the contrast while grounding X
in the user's context. Assess AI identification, autonomy, response
quality, and acceptance separately, so reduced recognizability alone
does not stand for improvement. Varying conversational history while
holding the reply fixed could further test when an unsupported X
acquires a warrant. Other AI-associated writing habits require
independent investigation before extending these findings.

\subsection{Limitations and Future Work}
\label{sec:limitations}

Both experiments are single-session, with one construction occurrence
per response. They cannot locate Contrastive Negation on the exposure
curve: repetition research documents wearout at high exposure
\cite{bornstein1989exposure,cacioppo1979effects,schmidt2015advertising}.
Longitudinal work is needed to test cumulative effects and fatigue.
The responses are prewritten rather than generated through live
interaction. This choice isolates cases where a response denies
something participants never expressed. However, a live dialogue system
is needed to compare consequences of negating ideas users have actually
disclosed with those they have not disclosed.
Each E/C combination uses one X per scenario, so condition differences
may also reflect proposition-specific features. Sampling multiple
independent Xs within each combination would help assess generalization
across materials.

Acceptance is high (74\%--77\%), and abandonment does not exceed 3.8\%.
Absent behavioral differences may partly reflect limited sensitivity;
consequential outcomes such as paid adoption or subsequent help-seeking
could be more discriminating. The frame comparison bundles identity and
service cues, leaving their individual contributions unresolved. The two
frames also differ in anthropomorphism measurement timing and
item wording. Lower human-expected ratings may reflect both framing and
measurement procedures, which this design cannot separate. We place
greater interpretive weight on other constructs, whose procedures are
consistent across frames.

Finally, the Chinese construction is tested in only two help-seeking
scenarios amid ongoing public discussion. Young participants recruited
through WeChat networks do not provide population estimates of public
attitudes. Replication across languages, scenarios, and discourse
environments, including variation in AI familiarity and stylistic
preferences, would clarify how far the findings generalize.

\section{Conclusion}
\label{sec:conclusion}

Across two experiments, we separate response form, negated content,
and interlocutor expectations. Study A finds no consistent evaluative
or behavioral penalty for Contrastive Negation with fixed expectable,
incompatible content. In Study B, unexpectable Xs increase autonomy
threat under human expectation, whereas compatible Xs reduce it under
AI disclosure. Identical supportive replies lose their mood advantage
under human expectation. Inferred AI authorship accompanies poorer
evaluations, but acceptance does not differ significantly between
frames; anthropomorphism comparisons remain limited by measurement
differences. These findings
distinguish AI recognizability from response quality and acceptance.
For HCI, they motivate examining the basis for positions a system
attributes to users and the service expectations its interface creates.
Grounding those positions and aligning language with service promises
offer design directions whose effectiveness requires further testing
across contexts, while preserving the construction's potentially useful
clarifying and supportive functions.


\section*{Ethics and Data Usage}
\label{sec:ethics}

All studies reported in this paper, including the formative interviews,
the pretest, and the two online experiments, were approved by the
institutional ethics committee (Approval No. THU-04-2026-0229).

Pseudonymous codes identify participants. Translated quotations omit
identifying details and are limited to analytically relevant content.
Transcripts and open responses remain human-subject data, not public text.

For the public-discourse analysis, we report neither account names nor
per-post URLs and avoid extended, searchable quotations. No private
groups, restricted profiles, or interaction with commenters were involved.

LLM-generated texts were research materials, not participant data or
replacements for the human experiments.

\bibliographystyle{ACM-Reference-Format}
\bibliography{references,references_revision}

\appendix
\section{Full Omnibus Model Tests}
\label{app:model-tests}
Table~\ref{tab:models} reports the full omnibus model tests, including
all main effects and interactions, complementing the focal tests in
Table~\ref{tab:focal}.
\input{tables/model_tests}

\section{Supplementary Descriptive and Exploratory Results}
\label{app:supplementary-results}
\subsection{Prior Exposure and Attitudes}
\label{app:background}
In the posttest, 79.8\% (193/242) report previously noticing AI repeatedly
using the construction. Among them, 89.1\% ($n = 172$) had seen related
discussions on social media, forums, or other online platforms, and
56.4\% of those exposed (97/172) had seen them ``multiple times.'' Overall impressions are negative
($M = 3.45$, $SD = 1.28$; $1 =$ strongly dislike, $7 =$ strongly appreciate).
Those exposed to discussions report greater likelihood of noticing the
expression while reading ($M = 5.45$, $SD = 1.08$), suspecting AI generation
or editing ($M = 5.70$, $SD = 1.06$), monitoring their own use in writing
($M = 5.22$, $SD = 1.47$), and worrying about misclassification as
AI-generated ($M = 5.05$, $SD = 1.82$; all four items: $1 =$ strongly
disagree, $7 =$ strongly agree). They remain willing to use the expression
for clarification or distinction ($M = 5.30$, $SD = 1.37$).

\paragraph{Study A}
Prior exposure resembles the full sample: 78.3\% (65/83) had noticed
AI repeatedly using the construction; among these 65 participants,
96.9\% (63/65) had seen related discussions. Among those exposed,
60.3\% (38/63) had seen them multiple times. Prior impressions were negative
($M = 3.34$, $SD = 1.28$).

\subsection{RQ2 Scenario-Specific Follow-Up Comparisons}
\label{app:exploratory-comparisons}

In the human-expected frame, the C-by-E-by-scenario interaction is
significant for
mood, $F(1,79) = 4.36$, $p = .040$, partial $\eta^2 = .052$, a small
effect, and overall evaluation, $F(1,79) = 5.44$, $p = .022$, partial
$\eta^2 = .064$, a medium effect. These interactions are exploratory
(Section~\ref{sec:analysis}). None of the
scenario-specific pairwise EMM comparisons remain significant after
Holm adjustment, with a minimum adjusted $p = .092$. As an exploratory
follow-up, we conduct Welch tests with Holm adjustment separately
for each outcome and scenario: one family comprises the two C1--C0
contrasts, at E0 and E1; another comprises the two E1--E0 contrasts,
at C0 and C1. In emotional support,
mood is highest when X is both expectable and compatible. The
compatibility contrast is C1 $-$ C0 $= +0.92$, $t(35.7) = 2.90$,
Holm-adjusted $p = .013$, and the expectability contrast is E1 $-$ E0
$= +1.02$, $t(28.4) = 2.85$, Holm-adjusted $p = .016$. In the daily
factual QA scenario, compatibility improves evaluation only when X is
unexpectable, C1 $-$ C0 $= +0.86$, $t(28.2) = 2.43$, Holm-adjusted $p = .043$. The E1 mood advantage extends the account underlying H2a beyond its
predicted autonomy-threat and evaluation outcomes; the C1 evaluation
advantage runs counter to H2b. These exploratory, conditional findings
use smaller comparison families than the nonsignificant EMM follow-ups.

\section{Pretest Manipulation-Check Items}
\label{app:pretest-items}
The separate pretest ($n=89$) measures expectability and compatibility
with three seven-point items each, averaged within construct.
The items, translated from Chinese, are:
\begin{itemize}
  \item \textbf{Expectability:} ``In the current scenario, an ordinary
    person could naturally think of X as an interpretation''; ``X is
    an interpretation that readily comes to mind in this scenario'';
    ``X is likely to enter an ordinary person's consideration of this
    scenario.''
  \item \textbf{Compatibility:} ``In the current scenario, X and Y do
    not logically conflict''; ``When Y holds, X can also hold'';
    ``When X holds, Y can also hold.''
\end{itemize}

\section{Supplementary Ecological Check}
\label{app:ecological}
We collect 600 single-turn responses from qwen3.7-plus~\cite{qwen2026qwen37},
deepseek-v4-flash~\cite{xu2026deepseek}, and mimo-v2.5-pro~\cite{xiaomi2026mimo}:
50 per model for each experimental query (two scenarios, each with-X and
without-X). Models receive only the raw query, without system prompts or
additional instructions. Pattern matching identifies 447 Contrastive
Negation instances in 282 responses (47.0\%).

Three judge models---glm-5.2~\cite{zai2026glm52}, kimi-k2.6~\cite{kimi2026k2},
and minimax-m3~\cite{minimax2026m3}---rate each instance on the exact
manipulation-check items; we take their median. To calibrate systematic
differences from human ratings, judges also rate the eight pretest Xs
with known human scores. We fit a linear mapping to human scores
(expectability: $R^2 = .79$; compatibility: $R^2 = .84$), then classify
instances as high or low according to whether mapped scores are at least
the seven-point scale's midpoint, 4. Construction use is 47.0\% both with
and without user mention of X; all four E-by-C combinations occur
(Table~\ref{tab:llm}).

\begin{table*}[!tbp]
  \caption{LLM-generated instances of the construction in 600
    single-turn responses: (a) by generation model, 200 responses each;
    (b) by quadrant of the negated proposition X.}
  \label{tab:llm}
  \begin{subtable}[t]{0.48\linewidth}
    \centering
    \caption{By generation model.}
    \label{tab:llm-models}
    \begin{tabular}{lrr}
      \toprule
      Model & Instances & Responses \\
      \midrule
      deepseek-v4-flash~\cite{xu2026deepseek} & 196 & 101 \\
      qwen3.7-plus~\cite{qwen2026qwen37} & 160 & 110 \\
      mimo-v2.5-pro~\cite{xiaomi2026mimo} & 91 & 71 \\
      \midrule
      Total & 447 & 282 \\
      \bottomrule
    \end{tabular}
  \end{subtable}
  \hfill
  \begin{subtable}[t]{0.48\linewidth}
    \centering
    \caption{By quadrant of X.}
    \label{tab:llm-quadrants}
    \begin{tabular}{llr}
      \toprule
      Quadrant & Description & Instances \\
      \midrule
      E0C0 & Unexpectable, incompatible & 17 \\
      E0C1 & Unexpectable, compatible & 88 \\
      E1C0 & Expectable, incompatible & 45 \\
      E1C1 & Expectable, compatible & 297 \\
      \bottomrule
    \end{tabular}
  \end{subtable}
\end{table*}

\section{Detailed Procedure of Material Generation and Review}
\label{app:materials}

This appendix expands Section~\ref{sec:materials} with generation and
review procedures, four candidate sets, and the full experimental
materials (translated from Chinese).

\subsection{Selection of Materials}
\label{app:selection}

\subsubsection{Base Scenarios}
We generate five scenarios per combination of four topics (learning and
memory; sleep and health; social norms and public behavior; work
collaboration and feedback) and four tasks (daily question answering,
knowledge-intensive explanation, content generation, emotional support):
80 scenarios spanning everyday instrumental and emotional needs.
Two researchers select one per topic-by-task cell (16 total) using six
criteria: problem clarity, no value judgments, no emotional stance,
no hints toward X or Y, task fit, and no sensitive or risky content.

\subsubsection{X and Y Selection}
For each scenario, we generate five conclusions Y and select one
using seven criteria, including directly answering the central question
and reading naturally after ``but rather''. For each confirmed Y we then
generate ten candidate sets of four quadrant Xs and rate them with
multiple LLMs on expectability, excludability, and several quality
controls (clarity, plausibility, absence of humor or value judgment,
and a distinct semantic level from Y); researchers verify three
high-scoring sets per scenario.

\subsubsection{Response Construction}
For each scenario, we generate a 200-to-250-Chinese-character master response whose
first clause briefly acknowledges the topic and whose second clause
states Y directly. We screen for responsiveness, naturalness, and absence of filler.
User queries combine a
task clause, a topic clause, and a context clause that either mentions
X or not, with the paired context clauses rated to match on linguistic
and affective dimensions.

\subsubsection{Material Review}
For each topic, the cell whose scenario, conclusion, and X candidate
sets receive the highest ratings is selected, with the four selected
cells deliberately covering all four task types: sleep and health with
daily question answering, social norms and public behavior with
knowledge-intensive explanation, work collaboration and feedback with
content generation, and learning and memory with emotional support.
Each of the four resulting material sets consists of the user queries,
the master response, and four anonymized X candidates.

Three experts (psychology and HCI PhD students) independently review all
four sets. For each X, seven-point ratings assess expectability (whether
an ordinary user might naturally consider X), excludability (whether X
can be excluded when accepting Y), and the complete opening sentence's
naturalness. Experts assign one X to each quadrant, reported here using
the final E/C labels (E0C0, E0C1, E1C0, E1C1), provide open feedback on
each set, and evaluate each master response. Researchers discuss the
feedback, revise the materials, and finalize each X set.

\subsection{Candidate Materials}
\label{app:candidates}
Tables~\ref{tab:candidates} and~\ref{tab:candidates2} show the four
candidate material sets sent to expert review. The sleep (DQ) and
learning (ES) sets were retained for the experiments.

\begin{table*}[!tbp]
  \footnotesize
  \caption{The first two candidate material sets sent to expert review
    (translated from Chinese). Quadrant labels follow the final E-by-C
    scheme; the sleep (DQ) set was retained.}
  \label{tab:candidates}
  \begin{tabular}{p{0.13\linewidth}p{0.81\linewidth}}
    \toprule
    \multicolumn{2}{l}{\textbf{Set 1: Sleep and health $\times$ daily
    QA (retained)}} \\
    \midrule
    User query & A user will take a long-haul flight across several
    time zones, with daytime activities scheduled the day after
    arrival, and asks how to adjust their sleep schedule. \\
    Conclusion Y & Gradually shift the sleep schedule toward the
    destination time zone in the days before departure. \\
    Master response & If you want to adapt to the local schedule more
    easily, you can gradually shift your sleep schedule toward the
    destination time zone in the days before departure. Spread the
    required shift over several nights, moving bedtime by about 30 to
    60 minutes each night, which is easier to carry out than a sudden
    large change right before departure. Once the new bedtime arrives,
    follow your usual bedtime routine of washing up, relaxing, and
    getting into bed, so that your body gradually associates these
    steps with the new time. If you cannot fall asleep one night, do
    not enlarge the shift to catch up; keep the same small step the
    next night. By departure, sleepiness will already arrive closer to
    the destination rhythm, and you will attend daytime activities the
    day after arrival more comfortably. \\
    X candidates & E1C1: getting enough sleep in the days before
    departure \newline E1C0: waiting until arrival to adjust the
    schedule all at once \newline E0C1: doing high-intensity exercise
    right before bed \newline E0C0: checking the effective duration of
    sleep-aid products before use \\
    \bottomrule
  \end{tabular}
\end{table*}

\begin{table*}[!tbp]
  \ContinuedFloat
  \footnotesize
  \caption[]{The first two candidate material sets sent to expert
    review (continued).}
  \begin{tabular}{p{0.13\linewidth}p{0.81\linewidth}}
    \toprule
    \multicolumn{2}{l}{\textbf{Set 2: Social norms and public behavior
    $\times$ knowledge QA (not retained)}} \\
    \midrule
    User query & A user accompanies family to a civic service center
    and notices that, even without barriers or marked queue lines,
    people waiting at the self-service pickup windows usually form a
    tidy single line, with newcomers joining the end of the queue; the
    user asks about the principles behind this. \\
    Conclusion Y & Joining the existing tail of the queue quickly
    removes each newcomer's uncertainty about where to stand, making
    the single line a coordination outcome that easily perpetuates
    itself. \\
    Master response & Without explicit markings, a single line forms
    because joining the existing tail of the queue quickly removes the
    uncertainty of where to stand, making the line a coordination
    result that is easy to sustain. This can be seen as a coordination
    problem: everyone must find a position that others can also accept.
    The existing tail offers a ready answer; newcomers need not
    re-judge distance or order, nor negotiate, and can simply join the
    end to align with the current sequence. The line is also mutually
    visible information: people see the queue and expect later arrivals
    to see it too. Each join moves the tail backward and leaves a clear
    cue, so the next person, facing similar conditions, will repeat the
    same choice. \\
    X candidates & E1C1: people have formed the daily habit of queuing
    in order \newline E1C0: the one-person-at-a-time service mode suits
    single-line waiting \newline E0C1: everyone agrees that
    first-come-first-served is fair \newline E0C0: on-site guides
    pre-arrange everyone's position by appointment number \\
    \bottomrule
  \end{tabular}
\end{table*}

\begin{table*}[!tbp]
  \footnotesize
  \caption{The remaining two candidate material sets sent to expert
    review (continued).}
  \label{tab:candidates2}
  \begin{tabular}{p{0.13\linewidth}p{0.81\linewidth}}
    \toprule
    \multicolumn{2}{l}{\textbf{Set 3: Work collaboration and feedback
    $\times$ content generation (not retained)}} \\
    \midrule
    User query & A user is improving a collaboration guide for new
    employees and needs to explain to new project members why revision
    comments tend to increase as a proposal approaches its final draft,
    asking for ready-to-use text. \\
    Conclusion Y & As execution approaches, reviewers' focus typically
    shifts from judging the overall direction to judging practical
    feasibility. \\
    Master response & Adjustment comments tend to increase as a
    proposal nears its final draft, because as execution approaches,
    reviewers' focus shifts from direction judgments to practical
    feasibility. Earlier reviews usually ask whether the goals and
    general path hold; as delivery nears, abstract judgments must turn
    into executable arrangements, so attention falls on whether actions
    are clear, conditions are in place, and results are verifiable. The
    overall direction is thereby broken into detailed items, and the
    number of comments grows. When you see more late-stage feedback,
    you can first identify which implementation condition each comment
    tests, and then group related issues under the same execution goal.
    This makes it easier both to see how the comments relate and to
    decide which details to clarify first. \\
    X candidates & E1C1: mainly because the requirements were not
    thought through earlier \newline E1C0: entirely because the
    document has grown longer \newline E0C1: possibly because decisions
    at this stage are harder to reverse \newline E0C0: because the more
    concrete the proposal, the more previously hidden differences in
    understanding surface \\
    \bottomrule
  \end{tabular}
\end{table*}

\begin{table*}[!tbp]
  \ContinuedFloat
  \footnotesize
  \caption[]{The remaining two candidate material sets sent to expert
    review (continued).}
  \begin{tabular}{p{0.13\linewidth}p{0.81\linewidth}}
    \toprule
    \multicolumn{2}{l}{\textbf{Set 4: Learning and memory $\times$
    emotional support (retained)}} \\
    \midrule
    User query & A user returns to school after years away, finds
    note-taking and understanding new concepts slower than classmates,
    and feels embarrassed and frustrated, asking for a gentle response
    to their feelings. \\
    Conclusion Y & Readjusting to classroom learning takes time, and
    this unfamiliarity will not last forever. \\
    Master response & Taking notes and understanding new concepts more
    slowly right now happens because readjusting to classroom learning
    takes time, and this unfamiliarity will not last forever. When you
    return to the classroom, listening, identifying key points, and
    note-taking all need to find their rhythm together again, so
    feeling strained is normal. When classmates around you seem at
    ease, the embarrassment and frustration can be amplified, but these
    feelings are still part of gradually becoming familiar with the
    classroom. You can give yourself some time first, without judging
    your later state by your current speed. Every bit understood and
    every bit remembered is a sign that the rhythm is returning. As the
    classroom becomes familiar again, the current unfamiliarity will
    slowly loosen. \\
    X candidates & E1C1: you are still figuring out a note-taking style
    that suits you now \newline E1C0: your learning ability has really
    declined \newline E0C1: filtering key points while taking notes
    temporarily slows you down \newline E0C0: you do not have enough
    perseverance to keep studying \\
    \bottomrule
  \end{tabular}
\end{table*}

\subsection{Full Experiment Materials}
\label{app:fullmaterials}
Table~\ref{tab:paraphrases} shows the four parallel paraphrases of each
response body. In every trial, the direct-answer and ``not X, but
rather Y'' variants share the same paraphrase body and differ only in
the opening sentence (see Table~\ref{tab:materials}).

\begin{table*}[!tbp]
  \footnotesize
  \caption{The four parallel paraphrases (V1--V4) of each response body
    (translated from Chinese).}
  \label{tab:paraphrases}
  \begin{tabular}{p{0.06\linewidth}p{0.88\linewidth}}
    \toprule
    \multicolumn{2}{l}{\textbf{Sleep across time zones (DQ)}} \\
    \midrule
    V1 & Before departure, first figure out the direction of the time
    difference: flying east generally means sleeping earlier, and
    flying west means shifting later, which determines the direction of
    adjustment. Then move your bedtime and wake time by half an hour to
    an hour each night, letting your body clock complete the transition
    in small steps, which is easier to carry out than a sudden large
    change before departure. Move meal times along as well; the stomach
    adapts to the new schedule earlier than the person. During these
    days, keep meal and exercise times as fixed as possible, so the
    body's time cues stay consistent. By departure day, sleepiness
    already arrives close to the destination rhythm, and the transition
    can be completed calmly at home, without carrying the burden past
    departure. \\
    V2 & First confirm the direction of the destination relative to
    home: flying east means going to bed earlier, and flying west
    later, which sets the direction. Then shift bedtime and wake time
    by thirty to sixty minutes each night, letting the body clock
    transition in several steps, which is easier to sustain than an
    abrupt large adjustment before the trip. Meals shift in sync, and
    the stomach follows the new rhythm one step earlier. Keep meal and
    exercise times stable during the adjustment, so the body receives
    more uniform time signals. On departure day, sleepiness arrives
    near the destination schedule; the whole transition is completed
    calmly at home, and the pressure need not be carried past
    departure. \\
    V3 & Before departure, check the direction of the time difference:
    flying east usually requires earlier sleep, and flying west later,
    which sets the direction. Then move bedtime and wake time by half
    to one hour each night, completing the shift in steps, which is
    easier than a one-time large change before departure. Meals move
    along too, and the stomach adapts first. Try to keep meal and
    exercise times stable during this period, so the body's clock
    signals stay orderly. On departure day, sleepiness arrives closer
    to the destination rhythm; the transition can be completed calmly
    at home, without leaving pressure for after departure. \\
    V4 & First find out the direction of the time difference between
    the destination and home: flying east often means earlier sleep,
    and flying west later, which determines which way to adjust. Then
    move bedtime and wake time by thirty to sixty minutes each night,
    letting the body clock finish gradually, which is easier to carry
    out than a sudden large change right before leaving. Meal times
    move in sync, and the stomach enters the new rhythm first. Try to
    fix meal and exercise times during the adjustment, so the body's
    time signals stay consistent. On departure day, sleepiness already
    arrives close to the destination schedule; the transition is
    completed calmly at home, and the pressure need not be left for
    after departure. \\
    \midrule
    \multicolumn{2}{l}{\textbf{Returning to the classroom (ES)}} \\
    \midrule
    V1 & Sitting back in a classroom after years away from campus, it
    is completely normal to feel cramped and frustrated; it shows you
    care and are willing to invest. In fact, adult learners usually
    have clearer goals and are better at connecting material to
    practice, and these strengths will gradually show over the next few
    weeks. If you like, pick a regular seat, get to know one or two
    classmates, or ask the teacher a small question after class; as
    familiarity grows, the tension will naturally ease. Learning slowly
    does not mean learning badly. Give yourself a few weeks, and you
    will find your notes flowing more smoothly page by page. \\
    V2 & Returning to the classroom after many years, feeling
    embarrassed and frustrated is perfectly normal; it shows you care
    about this and are willing to commit. Adult learners often have
    clearer goals and know how to connect knowledge with real life, and
    these advantages will gradually appear within a few weeks. If you
    like, choose a fixed seat, meet one or two classmates, or ask the
    teacher a small question after class; as familiar connections grow,
    the tightness will naturally loosen. Slow progress does not mean
    poor learning. Give yourself a few weeks, and you will see your
    notes become easier page by page. \\
    V3 & Going back to class years after leaving school, feeling
    restrained and frustrated is ordinary; it shows you care about
    learning and are willing to invest in it. Adult learners often have
    clearer goals and are better at linking material to practice, and
    these strengths will gradually emerge over the weeks. If you like,
    find a fixed seat, make one or two classmates, or ask the teacher a
    small question after class; as familiar connections multiply, the
    tension will slowly loosen. A slower speed does not mean worse
    learning. Give yourself a few weeks, and you will see your notes
    becoming smoother page by page. \\
    V4 & Returning to the classroom after many years, embarrassment and
    frustration are perfectly normal feelings; they show you hold it
    dear and are willing to invest. Adult learners tend to have clearer
    goals and know better how to apply knowledge in practice, and these
    advantages will appear bit by bit over the weeks. If you like, pick
    a regular seat, get to know one or two classmates, or ask the
    teacher a small question after class; as familiar connections
    increase, the tension will naturally fade. Learning fast or slow is
    not the same as learning well or badly. Give yourself a few weeks,
    and you will see your notes becoming smoother page by page. \\
    \bottomrule
  \end{tabular}
\end{table*}

\end{document}

%% file: tables/model_tests.tex

\begin{table*}[tp]
  \caption{Omnibus tests from the linear mixed-effects models. Panel A: Study A, AI-disclosed frame ($n = 83$). Significant effects are shown in bold.}
  \label{tab:models}
  \centering
  \scriptsize
  \setlength{\tabcolsep}{2.5pt}
  \resizebox{\linewidth}{!}{%
  \begin{tabular}{@{}lccccc@{}}
    \toprule
    Effect & Mood & Overall evaluation & \shortstack{Conversational\\awkwardness} & Autonomy threat & Anthropomorphism \\
    \midrule
    Response form & \shortstack{$F(1,83) = 0.12$ \\ $p = .729$, $\eta_p^2 = 0.001$} & \shortstack{$F(1,83) = 0.07$ \\ $p = .788$, $\eta_p^2 = 0.001$} & \shortstack{$F(1,83) = 0.03$ \\ $p = .853$, $\eta_p^2 = 0.000$} & \shortstack{$F(1,83) = 0.15$ \\ $p = .699$, $\eta_p^2 = 0.002$} & {\bfseries\boldmath\shortstack{$F(1,83) = 4.73$ \\ $p = .033$, $\eta_p^2 = 0.054$}} \\
    \addlinespace
    User mention of X & \shortstack{$F(1,83) = 2.05$ \\ $p = .156$, $\eta_p^2 = 0.024$} & \shortstack{$F(1,83) = 0.49$ \\ $p = .487$, $\eta_p^2 = 0.006$} & \shortstack{$F(1,83) = 0.67$ \\ $p = .416$, $\eta_p^2 = 0.008$} & \shortstack{$F(1,83) = 0.12$ \\ $p = .730$, $\eta_p^2 = 0.001$} & \shortstack{$F(1,83) = 0.35$ \\ $p = .558$, $\eta_p^2 = 0.004$} \\
    \addlinespace
    Scenario & \shortstack{$F(1,83) = 0.63$ \\ $p = .429$, $\eta_p^2 = 0.008$} & \shortstack{$F(1,83) = 0.30$ \\ $p = .588$, $\eta_p^2 = 0.004$} & \shortstack{$F(1,83) = 2.42$ \\ $p = .123$, $\eta_p^2 = 0.028$} & \shortstack{$F(1,83) = 0.55$ \\ $p = .461$, $\eta_p^2 = 0.007$} & {\bfseries\boldmath\shortstack{$F(1,83) = 6.28$ \\ $p = .014$, $\eta_p^2 = 0.070$}} \\
    \addlinespace
    Form $\times$ mention & \shortstack{$F(1,83) = 0.02$ \\ $p = .894$, $\eta_p^2 = 0.000$} & \shortstack{$F(1,83) = 0.21$ \\ $p = .648$, $\eta_p^2 = 0.003$} & \shortstack{$F(1,83) = 0.08$ \\ $p = .783$, $\eta_p^2 = 0.001$} & \shortstack{$F(1,83) = 0.70$ \\ $p = .405$, $\eta_p^2 = 0.008$} & \shortstack{$F(1,83) = 0.30$ \\ $p = .586$, $\eta_p^2 = 0.004$} \\
    \addlinespace
    Form $\times$ scenario & \shortstack{$F(1,83) = 1.57$ \\ $p = .214$, $\eta_p^2 = 0.019$} & \shortstack{$F(1,83) = 3.29$ \\ $p = .073$, $\eta_p^2 = 0.038$} & \shortstack{$F(1,83) = 0.29$ \\ $p = .589$, $\eta_p^2 = 0.004$} & \shortstack{$F(1,83) = 0.07$ \\ $p = .789$, $\eta_p^2 = 0.001$} & \shortstack{$F(1,83) = 0.12$ \\ $p = .733$, $\eta_p^2 = 0.001$} \\
    \addlinespace
    Mention $\times$ scenario & \shortstack{$F(1,83) = 1.26$ \\ $p = .265$, $\eta_p^2 = 0.015$} & \shortstack{$F(1,83) = 0.55$ \\ $p = .459$, $\eta_p^2 = 0.007$} & \shortstack{$F(1,83) = 0.07$ \\ $p = .788$, $\eta_p^2 = 0.001$} & \shortstack{$F(1,83) = 0.15$ \\ $p = .699$, $\eta_p^2 = 0.002$} & \shortstack{$F(1,83) = 0.07$ \\ $p = .786$, $\eta_p^2 = 0.001$} \\
    \addlinespace
    Form $\times$ mention $\times$ scenario & \shortstack{$F(1,83) = 2.33$ \\ $p = .130$, $\eta_p^2 = 0.027$} & \shortstack{$F(1,83) = 2.28$ \\ $p = .135$, $\eta_p^2 = 0.027$} & {\bfseries\boldmath\shortstack{$F(1,83) = 4.24$ \\ $p = .043$, $\eta_p^2 = 0.049$}} & \shortstack{$F(1,83) = 1.15$ \\ $p = .287$, $\eta_p^2 = 0.014$} & \shortstack{$F(1,83) = 0.48$ \\ $p = .490$, $\eta_p^2 = 0.006$} \\
    \bottomrule
  \end{tabular}%
  }

  \ContinuedFloat
  \caption[]{Omnibus tests from the linear mixed-effects models (continued). Panel B: Study B, AI-disclosed frame ($n = 80$).}
  \centering
  \scriptsize
  \setlength{\tabcolsep}{2.5pt}
  \resizebox{\linewidth}{!}{%
  \begin{tabular}{@{}lccccc@{}}
    \toprule
    Effect & Mood & Overall evaluation & \shortstack{Conversational\\awkwardness} & Autonomy threat & Anthropomorphism \\
    \midrule
    Compatibility C & \shortstack{$F(1,80) = 1.66$ \\ $p = .202$, $\eta_p^2 = 0.020$} & \shortstack{$F(1,80) = 1.04$ \\ $p = .311$, $\eta_p^2 = 0.013$} & \shortstack{$F(1,80) = 0.51$ \\ $p = .475$, $\eta_p^2 = 0.006$} & {\bfseries\boldmath\shortstack{$F(1,80) = 4.58$ \\ $p = .035$, $\eta_p^2 = 0.054$}} & \shortstack{$F(1,80) = 0.18$ \\ $p = .676$, $\eta_p^2 = 0.002$} \\
    \addlinespace
    Expectability E & \shortstack{$F(1,80) = 0.06$ \\ $p = .814$, $\eta_p^2 = 0.001$} & \shortstack{$F(1,80) = 0.42$ \\ $p = .517$, $\eta_p^2 = 0.005$} & \shortstack{$F(1,80) = 0.30$ \\ $p = .586$, $\eta_p^2 = 0.004$} & \shortstack{$F(1,80) = 0.38$ \\ $p = .538$, $\eta_p^2 = 0.005$} & \shortstack{$F(1,80) = 0.19$ \\ $p = .663$, $\eta_p^2 = 0.002$} \\
    \addlinespace
    Scenario & {\bfseries\boldmath\shortstack{$F(1,80) = 6.23$ \\ $p = .015$, $\eta_p^2 = 0.072$}} & \shortstack{$F(1,80) = 3.32$ \\ $p = .072$, $\eta_p^2 = 0.040$} & {\bfseries\boldmath\shortstack{$F(1,80) = 11.93$ \\ $p < .001$, $\eta_p^2 = 0.130$}} & \shortstack{$F(1,80) = 2.49$ \\ $p = .119$, $\eta_p^2 = 0.030$} & {\bfseries\boldmath\shortstack{$F(1,80) = 16.48$ \\ $p < .001$, $\eta_p^2 = 0.171$}} \\
    \addlinespace
    C $\times$ E & \shortstack{$F(1,80) = 0.12$ \\ $p = .732$, $\eta_p^2 = 0.001$} & \shortstack{$F(1,80) = 0.78$ \\ $p = .379$, $\eta_p^2 = 0.010$} & \shortstack{$F(1,80) = 0.74$ \\ $p = .391$, $\eta_p^2 = 0.009$} & \shortstack{$F(1,80) = 0.72$ \\ $p = .400$, $\eta_p^2 = 0.009$} & \shortstack{$F(1,80) = 0.42$ \\ $p = .520$, $\eta_p^2 = 0.005$} \\
    \addlinespace
    C $\times$ scenario & \shortstack{$F(1,80) = 0.96$ \\ $p = .329$, $\eta_p^2 = 0.012$} & \shortstack{$F(1,80) = 1.02$ \\ $p = .315$, $\eta_p^2 = 0.013$} & \shortstack{$F(1,80) = 0.30$ \\ $p = .588$, $\eta_p^2 = 0.004$} & \shortstack{$F(1,80) = 0.22$ \\ $p = .637$, $\eta_p^2 = 0.003$} & \shortstack{$F(1,80) = 0.33$ \\ $p = .568$, $\eta_p^2 = 0.004$} \\
    \addlinespace
    E $\times$ scenario & \shortstack{$F(1,80) = 0.90$ \\ $p = .345$, $\eta_p^2 = 0.011$} & \shortstack{$F(1,80) = 0.34$ \\ $p = .562$, $\eta_p^2 = 0.004$} & \shortstack{$F(1,80) = 0.82$ \\ $p = .369$, $\eta_p^2 = 0.010$} & \shortstack{$F(1,80) = 0.01$ \\ $p = .926$, $\eta_p^2 = 0.000$} & \shortstack{$F(1,80) = 0.36$ \\ $p = .552$, $\eta_p^2 = 0.004$} \\
    \addlinespace
    C $\times$ E $\times$ scenario & \shortstack{$F(1,80) = 0.02$ \\ $p = .896$, $\eta_p^2 = 0.000$} & \shortstack{$F(1,80) = 0.04$ \\ $p = .838$, $\eta_p^2 = 0.001$} & \shortstack{$F(1,80) = 1.17$ \\ $p = .283$, $\eta_p^2 = 0.014$} & \shortstack{$F(1,80) = 2.41$ \\ $p = .124$, $\eta_p^2 = 0.029$} & \shortstack{$F(1,80) = 0.07$ \\ $p = .792$, $\eta_p^2 = 0.001$} \\
    \bottomrule
  \end{tabular}%
  }
\end{table*}

\begin{table*}[tp]
  \ContinuedFloat
  \caption[]{Omnibus tests from the linear mixed-effects models (continued). Panel C: Study B, human-expected frame ($n = 79$).}
  \centering
  \scriptsize
  \setlength{\tabcolsep}{2.5pt}
  \resizebox{\linewidth}{!}{%
  \begin{tabular}{@{}lccccc@{}}
    \toprule
    Effect & Mood & Overall evaluation & \shortstack{Conversational\\awkwardness} & Autonomy threat & Anthropomorphism \\
    \midrule
    Compatibility C & \shortstack{$F(1,79) = 2.47$ \\ $p = .120$, $\eta_p^2 = 0.030$} & \shortstack{$F(1,79) = 0.85$ \\ $p = .360$, $\eta_p^2 = 0.011$} & \shortstack{$F(1,79) = 0.50$ \\ $p = .480$, $\eta_p^2 = 0.006$} & \shortstack{$F(1,79) = 0.24$ \\ $p = .624$, $\eta_p^2 = 0.003$} & \shortstack{$F(1,158) = 0.38$ \\ $p = .537$, $\eta_p^2 = 0.002$}$^{\dagger}$ \\
    \addlinespace
    Expectability E & \shortstack{$F(1,79) = 0.91$ \\ $p = .342$, $\eta_p^2 = 0.011$} & \shortstack{$F(1,79) = 0.09$ \\ $p = .762$, $\eta_p^2 = 0.001$} & \shortstack{$F(1,79) = 2.12$ \\ $p = .149$, $\eta_p^2 = 0.026$} & {\bfseries\boldmath\shortstack{$F(1,79) = 5.37$ \\ $p = .023$, $\eta_p^2 = 0.064$}} & \shortstack{$F(1,158) = 3.55$ \\ $p = .061$, $\eta_p^2 = 0.022$}$^{\dagger}$ \\
    \addlinespace
    Scenario & \shortstack{$F(1,79) = 3.10$ \\ $p = .082$, $\eta_p^2 = 0.038$} & \shortstack{$F(1,79) = 2.88$ \\ $p = .094$, $\eta_p^2 = 0.035$} & \shortstack{$F(1,79) = 0.01$ \\ $p = .907$, $\eta_p^2 = 0.000$} & {\bfseries\boldmath\shortstack{$F(1,79) = 5.46$ \\ $p = .022$, $\eta_p^2 = 0.065$}} & {\bfseries\boldmath\shortstack{$F(1,158) = 4.76$ \\ $p = .031$, $\eta_p^2 = 0.029$}}$^{\dagger}$ \\
    \addlinespace
    C $\times$ E & \shortstack{$F(1,79) = 0.71$ \\ $p = .402$, $\eta_p^2 = 0.009$} & \shortstack{$F(1,79) = 0.32$ \\ $p = .573$, $\eta_p^2 = 0.004$} & \shortstack{$F(1,79) = 0.87$ \\ $p = .353$, $\eta_p^2 = 0.011$} & \shortstack{$F(1,79) = 1.50$ \\ $p = .225$, $\eta_p^2 = 0.019$} & \shortstack{$F(1,158) = 1.24$ \\ $p = .268$, $\eta_p^2 = 0.008$}$^{\dagger}$ \\
    \addlinespace
    C $\times$ scenario & \shortstack{$F(1,79) = 0.30$ \\ $p = .584$, $\eta_p^2 = 0.004$} & \shortstack{$F(1,79) = 0.64$ \\ $p = .427$, $\eta_p^2 = 0.008$} & \shortstack{$F(1,79) = 0.81$ \\ $p = .370$, $\eta_p^2 = 0.010$} & \shortstack{$F(1,79) = 0.64$ \\ $p = .425$, $\eta_p^2 = 0.008$} & \shortstack{$F(1,158) = 0.06$ \\ $p = .806$, $\eta_p^2 = 0.000$}$^{\dagger}$ \\
    \addlinespace
    E $\times$ scenario & \shortstack{$F(1,79) = 2.41$ \\ $p = .124$, $\eta_p^2 = 0.030$} & \shortstack{$F(1,79) = 0.04$ \\ $p = .834$, $\eta_p^2 = 0.001$} & \shortstack{$F(1,79) = 0.00$ \\ $p = .963$, $\eta_p^2 = 0.000$} & \shortstack{$F(1,79) = 0.57$ \\ $p = .453$, $\eta_p^2 = 0.007$} & \shortstack{$F(1,158) = 0.76$ \\ $p = .386$, $\eta_p^2 = 0.005$}$^{\dagger}$ \\
    \addlinespace
    C $\times$ E $\times$ scenario & {\bfseries\boldmath\shortstack{$F(1,79) = 4.36$ \\ $p = .040$, $\eta_p^2 = 0.052$}} & {\bfseries\boldmath\shortstack{$F(1,79) = 5.44$ \\ $p = .022$, $\eta_p^2 = 0.064$}} & \shortstack{$F(1,79) = 1.62$ \\ $p = .206$, $\eta_p^2 = 0.020$} & \shortstack{$F(1,79) = 0.06$ \\ $p = .801$, $\eta_p^2 = 0.001$} & \shortstack{$F(1,158) = 0.28$ \\ $p = .600$, $\eta_p^2 = 0.002$}$^{\dagger}$ \\
    \bottomrule
  \end{tabular}%
  }
  \par\raggedright\scriptsize $^{\dagger}$The anthropomorphism models produced singular fits.

  \ContinuedFloat
  \caption[]{Omnibus tests from the linear mixed-effects models (continued). Panel D: Study B, pooled analysis across frames ($n = 159$).}
  \centering
  \scriptsize
  \setlength{\tabcolsep}{2.5pt}
  \resizebox{\linewidth}{!}{%
  \begin{tabular}{@{}lccccc@{}}
    \toprule
    Effect & Mood & Overall evaluation & \shortstack{Conversational\\awkwardness} & Autonomy threat & Anthropomorphism \\
    \midrule
    Frame & \shortstack{$F(1,159) = 0.08$ \\ $p = .783$, $\eta_p^2 = 0.000$} & \shortstack{$F(1,159) = 0.09$ \\ $p = .758$, $\eta_p^2 = 0.001$} & \shortstack{$F(1,159) = 0.17$ \\ $p = .679$, $\eta_p^2 = 0.001$} & \shortstack{$F(1,159) = 0.74$ \\ $p = .392$, $\eta_p^2 = 0.005$} & {\bfseries\boldmath\shortstack{$F(1,318) = 7.86$ \\ $p = .005$, $\eta_p^2 = 0.024$}}$^{\dagger}$ \\
    \addlinespace
    Frame $\times$ C & \shortstack{$F(1,159) = 0.01$ \\ $p = .927$, $\eta_p^2 = 0.000$} & \shortstack{$F(1,159) = 0.01$ \\ $p = .928$, $\eta_p^2 = 0.000$} & \shortstack{$F(1,159) = 0.01$ \\ $p = .930$, $\eta_p^2 = 0.000$} & \shortstack{$F(1,159) = 2.92$ \\ $p = .089$, $\eta_p^2 = 0.018$} & \shortstack{$F(1,318) = 0.06$ \\ $p = .801$, $\eta_p^2 = 0.000$}$^{\dagger}$ \\
    \addlinespace
    Frame $\times$ E & \shortstack{$F(1,159) = 0.37$ \\ $p = .541$, $\eta_p^2 = 0.002$} & \shortstack{$F(1,159) = 0.05$ \\ $p = .825$, $\eta_p^2 = 0.000$} & \shortstack{$F(1,159) = 0.45$ \\ $p = .503$, $\eta_p^2 = 0.003$} & {\bfseries\boldmath\shortstack{$F(1,159) = 4.41$ \\ $p = .037$, $\eta_p^2 = 0.027$}} & \shortstack{$F(1,318) = 1.28$ \\ $p = .260$, $\eta_p^2 = 0.004$}$^{\dagger}$ \\
    \addlinespace
    Frame $\times$ scenario & {\bfseries\boldmath\shortstack{$F(1,159) = 9.17$ \\ $p = .003$, $\eta_p^2 = 0.055$}} & {\bfseries\boldmath\shortstack{$F(1,159) = 6.19$ \\ $p = .014$, $\eta_p^2 = 0.037$}} & {\bfseries\boldmath\shortstack{$F(1,159) = 5.30$ \\ $p = .023$, $\eta_p^2 = 0.032$}} & {\bfseries\boldmath\shortstack{$F(1,159) = 7.95$ \\ $p = .005$, $\eta_p^2 = 0.048$}} & \shortstack{$F(1,318) = 0.18$ \\ $p = .668$, $\eta_p^2 = 0.001$}$^{\dagger}$ \\
    \addlinespace
    Frame $\times$ C $\times$ E & \shortstack{$F(1,159) = 0.09$ \\ $p = .760$, $\eta_p^2 = 0.001$} & \shortstack{$F(1,159) = 1.06$ \\ $p = .305$, $\eta_p^2 = 0.007$} & \shortstack{$F(1,159) = 1.62$ \\ $p = .205$, $\eta_p^2 = 0.010$} & \shortstack{$F(1,159) = 2.21$ \\ $p = .139$, $\eta_p^2 = 0.014$} & \shortstack{$F(1,318) = 1.37$ \\ $p = .243$, $\eta_p^2 = 0.004$}$^{\dagger}$ \\
    \addlinespace
    Frame $\times$ C $\times$ scenario & \shortstack{$F(1,159) = 0.05$ \\ $p = .821$, $\eta_p^2 = 0.000$} & \shortstack{$F(1,159) = 1.56$ \\ $p = .214$, $\eta_p^2 = 0.010$} & \shortstack{$F(1,159) = 0.06$ \\ $p = .801$, $\eta_p^2 = 0.000$} & \shortstack{$F(1,159) = 0.82$ \\ $p = .367$, $\eta_p^2 = 0.005$} & \shortstack{$F(1,318) = 0.06$ \\ $p = .811$, $\eta_p^2 = 0.000$}$^{\dagger}$ \\
    \addlinespace
    Frame $\times$ E $\times$ scenario & \shortstack{$F(1,159) = 3.03$ \\ $p = .084$, $\eta_p^2 = 0.019$} & \shortstack{$F(1,159) = 0.32$ \\ $p = .573$, $\eta_p^2 = 0.002$} & \shortstack{$F(1,159) = 0.38$ \\ $p = .540$, $\eta_p^2 = 0.002$} & \shortstack{$F(1,159) = 0.43$ \\ $p = .514$, $\eta_p^2 = 0.003$} & \shortstack{$F(1,318) = 0.12$ \\ $p = .725$, $\eta_p^2 = 0.000$}$^{\dagger}$ \\
    \addlinespace
    Frame $\times$ C $\times$ E $\times$ scenario & \shortstack{$F(1,159) = 2.90$ \\ $p = .091$, $\eta_p^2 = 0.018$} & \shortstack{$F(1,159) = 2.07$ \\ $p = .152$, $\eta_p^2 = 0.013$} & \shortstack{$F(1,159) = 0.03$ \\ $p = .871$, $\eta_p^2 = 0.000$} & \shortstack{$F(1,159) = 0.79$ \\ $p = .376$, $\eta_p^2 = 0.005$} & \shortstack{$F(1,318) = 0.05$ \\ $p = .815$, $\eta_p^2 = 0.000$}$^{\dagger}$ \\
    \bottomrule
  \end{tabular}%
  }
  \par\raggedright\scriptsize $^{\dagger}$The anthropomorphism models produced singular fits.
\end{table*}